\documentclass[twocolumn,superscriptaddress,showpacs,nofootinbib,notitlepage,preprintnumbers,secnumarabic,amssymb, nobibnotes, aps, prd, 10pt]{revtex4-2}
\usepackage[utf8]{inputenc}
\usepackage{graphicx}
\usepackage{latexsym,amsmath,amssymb,amsthm,lmodern,float,url,bm,IEEEtrantools}

\usepackage{mathtools}
\usepackage{natbib}
\usepackage{color}
\usepackage{microtype}
\usepackage{import}
\usepackage{bbold}
\usepackage[dvipsnames]{xcolor}
\usepackage[plain]{fancyref}
\usepackage{varioref}
\usepackage{slashed}
\usepackage{multirow}
\usepackage{tikz}

\usepackage{listings}
\usepackage{physics}
\usepackage{comment}
\usetikzlibrary{backgrounds}
\usetikzlibrary{arrows,shapes}
\usetikzlibrary{tikzmark}
\usetikzlibrary{calc}
\usetikzlibrary{positioning}
\usetikzlibrary{quantikz2}
\usepackage[normalem]{ulem}
\usepackage{mathtools, nccmath}
\usepackage{wrapfig}
\usepackage{comment}
\usepackage{bbm}
\usepackage[export]{adjustbox}

\definecolor{dartmouthgreen}{rgb}{0.05, 0.5, 0.06}

\definecolor{teal}{rgb}{0.0, 0.5, 0.5}

\definecolor{orange}{rgb}{1,0.5,0}

\newcommand{\QCD}{\textsc{qcd}}
\newcommand{\LQCD}{L\textsc{qcd}}

\usepackage[pdfusetitle]{hyperref}
\hypersetup{pdflang={English},colorlinks=true,linkcolor=RoyalBlue,citecolor=RoyalBlue,urlcolor=RoyalBlue} 
\usepackage[capitalise]{cleveref}

\usepackage{orcidlink}

\usepackage{todonotes}

\hypersetup{%
 bookmarksnumbered=true,
 pdftitle = {},
 pdfsubject = {},
 pdfauthor = {},
 pdfkeywords = {}
}

\usepackage{orcidlink}

\newcommand{\fnal}{\affiliation{Fermi National Accelerator Laboratory, 
Batavia, IL 60510, USA}}

\begin{document}
\preprint{FERMILAB-PUB-26-0856-STUDENT-T}
\author{Luis Hidalgo\,\orcidlink{0000-0002-5968-5935}}
\email{luisdh2@illinois.edu}
\affiliation{Department of Physics, University of Illinois, Urbana, IL 61801}
\author{Edison M. Murairi\,\orcidlink{0000-0002-1639-6308}}
\thanks{Currently at Alice \& Bob Paris, France}
\fnal

\author{Henry Lamm\,\orcidlink{0000-0003-3033-0791}}
\email{hlamm@fnal.gov}
\fnal
\author{Erik J. Gustafson\,\orcidlink{0000-0001-7217-5692}}
\thanks{Currently at KBR, Inc. Houston, Tx}
\affiliation{Universities Space Research Association, Research Institute for Advanced Computer Science (RIACS).}

\title{Primitive Quantum Gates for Lattice Gauge Theories with Fermions}

\begin{abstract}
Quantum simulations of lattice gauge theories require fermionic interactions. In this work, we enumerate a set of group- and digitization-agnostic primitive gates for simulating the gauge-invariant interactions included in common lattice gauge theory Hamiltonians for Wilson and staggered fermions.  Using multiple discrete subgroup approximations as an example, we explicitly construct these gates for SU(2) and SU(3) and provide resource estimates for fault-tolerant quantum simulations.  For a fiducial $3d$ simulation on a $10^3$ lattice with 50 Trotter steps and one fermion flavor, the necessary resources are between $7.6\times10^{8}$ and $3.7\times10^{10}$ T gates with staggered fermions and between $2.6\times10^{9}$ and $8.7\times10^{10}$ T gates with Wilson fermions, depending on the subgroup. 
\end{abstract}

\maketitle

\tableofcontents

\section{Introduction}
\label{sec:introduction}
\begin{figure}[!b]
    \includegraphics[width=1\linewidth]{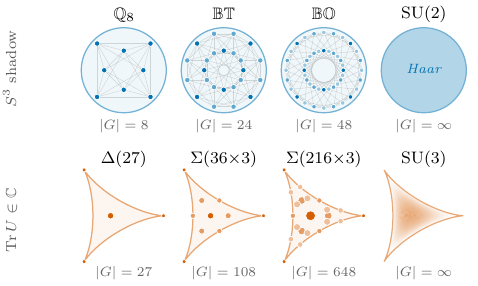}
    \caption{Discrete subgroup approximation. Top: elements of $\mathbb{G}\subset$ SU(2), as unit quaternions on $S^3$ projected onto a plane (lines join nearest neighbors). Bottom: $\mathrm{Tr}\,U$ for $\mathbb{G}\subset$ SU(3). The area counts the elements with that trace. Darker markers belong to smaller subgroups.}
    \label{fig:dsa_pic}
\end{figure}

As fault-tolerant quantum computers become a reality, the particle physics community will be able to study new phenomena that are too hard to simulate classically, such as those at particle colliders~\cite{Jordan:2011ci,Davoudi:2024wyv,Lamm:2019uyc,Mueller:2019qqj,Echevarria:2020wct,Cohen:2021imf,Barata:2022wim,Hidalgo:2023wzr,Turco:2023rmx,Li:2024nod,Li:2023kex,Turro:2025sec,Lee:2024jnt,Turro:2024pxu,Gustafson:2021imb,Barata:2023clv,Grieninger:2024axp,Grieninger:2024cdl,Chen:2025zeh,Burbano:2025pef,Draper:2025nku} or in the early universe~\cite{Yang:2019kbb,Lewis:2019oyx,Milsted:2020jmf,Gong:2025lmj,Liu:2020wtr,Carena:2024peb,Abel:2025pxa}. In anticipation of this, much effort has gone into developing techniques for simulating pure lattice gauge theories (LGTs) in 2 and 3 spatial dimensions~\cite{Carena:2021ltu,Meth:2023wzd,Rhodes:2024zbr,Cochran:2024rwe,Ciavarella:2025bsg,Ciavarella:2025tdl,Rosanowski:2025nck,Kane:2025ybw,Balaji:2025yua,Ciavarella:2024fzw,Cataldi:2025cyo,Burbano:2025pef} and 1 spatial dimension for theories including matter~\cite{Hauke:2013jga,Martinez:2016yna,Klco:2018kyo,Klco:2019evd,Charles:2023zbl,Calajo:2024qrc,Farrell:2024fit,Than:2024zaj,Pomarico:2025ngp,Li:2025sgo}. Unfortunately, rigorous and efficient methods for simulating fermions in higher dimensions are less developed~\cite{Zohar:2014qma,Zohar:2018cwb,Zohar:2018nvl,Zohar:2019ygc,Kan:2021xfc,Florio:2023kel,Rhodes:2024zbr,Gaz:2025ptu,Modi:2026syn,Rhodes:2026atz,Hidalgo:2026zsz,Davoudi:2026pcu,Jordan:2014tma,Zohar:2021nyc,Zache:2023cfj}. These methods will be needed to study many open problems in quantum chromodynamics (\QCD{}).

In this work, we build a group-agnostic and scalable set of gauge group primitives that add fermions to LGTs. Specifically, we build staggered and Wilson fermions coupled to non-abelian gauge bosons. Beyond this, we give these primitives explicitly when the gauge digitization is the discrete subgroup approximation~\cite{Bender:2018rdp,Lamm:2019bik,Alam:2021uuq,Fromm:2022vaj,Gustafson:2022xdt,Gustafson:2023kvd,Lamm:2024jnl,Gustafson:2024kym,Murairi:2024xpc,Calliari:2025igs,Perez:2025cxl,Gaz:2025ptu,Pasztor:2026pte}, although for other digitizations the same steps apply.

In the discrete subgroup approximation, the continuous gauge fields are replaced with a regular polyhedral-like covering of the group (see Fig.~\ref{fig:dsa_pic}). This digitization renders the encoding gauge invariant and retains local symmetry operations that can be used for additional layers of error correcting procedures~
\cite{rajput2021quantum,Carena:2024dzu,Spagnoli:2024mib,Kurkcuoglu:2025gik}.

Moreover, the cost of many of the native gates grows only \mbox{(poly-)logarithmically} as the group approximations become denser~\cite{Hoyer:1997qc,beals1997quantum, Pueschel:1998zzo,moore2003generic,childs2010quantum,Kawano:2015ozw,Murairi:2024xpc}. However, this approximation has errors that grow as one nears the continuum limit. Freeze-out transitions occur once the lattice spacing falls below a critical value~\cite{Alexandru:2019nsa,Gustafson:2024kym,Assi:2024pdn}.

If one gives up the group structure, one can make denser digitizations with meshes~\cite{Lisboa:1982jj,Hartung:2022hoz,Jakobs:2023lpp,Romiti:2023hbd,Jakobs:2025rvz}. Another finite-dimensional digitization, fuzzy gauge theories, replaces the group elements by a finite space of noncommutative matrices~\cite{Alexandru:2023qzd}. Fuzzy gauge theories have many of the same properties of discrete subgroups and so they can be treated in the same way. Other encodings which rely on the electric field bases can be used after defining a group Fourier transform.  These include basis truncation schemes~\cite{Zohar:2012xf,Zohar:2012ay,Zohar:2013zla,Zohar:2015hwa,Unmuth-Yockey:2018ugm,Unmuth-Yockey:2018xak, Klco:2019evd, Farrell:2023fgd, Farrell:2024fit, Ciavarella:2024lsp,Illa:2024kmf,Ciavarella:2021nmj, Bazavov:2015kka, Zhang:2018ufj,PhysRevD.99.114507,Bauer:2021gek,Grabowska:2022uos,Buser:2020uzs,Bhattacharya:2020gpm,Kavaki:2024ijd,Calajo:2024qrc,Murairi:2022zdg,Balaji:2025afl,Balaji:2025yua}, q-deformed groups~\cite{Zache:2023dko,Webb-Mack:2026bkg}, renormalized dual basis~\cite{Fontana:2024rux,Miranda-Riaza:2025fus}, quantum link models~\cite{Luo:2019vmi,Singh:2019jog,Singh:2019uwd,Wiese:2014rla,Brower:2020huh,Mathis:2020fuo,Halimeh:2020xfd,budde2024quantum,Osborne:2024zpx,Osborne:2023rzx}, loop-string-hadron~\cite{Davoudi:2022xmb,Raychowdhury:2018osk,Kadam:2023gli,Davoudi:2020yln,Mathew:2022nep}, and orbifold lattice~\cite{Buser:2020cvn,Bergner:2024qjl,Halimeh:2024bth,Bergner:2025zkj,Lamm:2026zzl,Hanada:2026zab,Bergner:2026duh} encodings. While these allow for an extendable truncation, they do not have the resource scalings of the discrete subgroup approximation, nor retain the local symmetry syndrome measurements for error correction. Also, the gate structure for many digitizations changes as the truncation is refined. 

We order our paper as follows. In Sec.~\ref{sec:hamiltonian}, we cover the two fermionic discretizations, Wilson and staggered, that we use as well as the group- and encoding-agnostic structure of the fermion hopping primitive gate. The fault-tolerant resources we use to estimate the simulation costs follow in Sec.~\ref{sec:ftgates}. The color diagonalization gates are provided in Sec.~\ref{sec:gauge}. Sec.~\ref{sec:spin} discusses spin diagonalization procedures. This is followed by a treatment of the hopping term between neighboring sites in Sec.~\ref{sec:hopping}, and the mass term in Sec.~\ref{sec:mass}. In Sec.~\ref{sec:resources}, we use our primitives to make resource estimations for quantum advantage in gauge theories including \QCD{}, before concluding in Sec.~\ref{sec:conclusions} with a summary and outlook.

\section{The Fermionic Hamiltonian}
\label{sec:hamiltonian}

Many discretizations of fermions exist, and each has its own balance between how clear it is in theory and how cheap it is to compute~\cite{Gattringer:2010zz}. These include, but are not limited to, staggered~\cite{Kogut:1974ag, Susskind:1976jm}, Wilson~\cite{Wilson:1974sk,Wilson:1975id,Zache:2018jbt,Bharadwaj:2025idp}, domain-wall~\cite{Kaplan:1992bt}, and overlap~\cite{Neuberger:1997fp,Singh:2025sye,Lamm:2026xqk}. Different choices change what spinor degrees of freedom appear per site. In this section, we consider the two most commonly used ones: Wilson and staggered.

Wilson and staggered fermions each have strengths and weaknesses, and these are complementary. Wilson fermions explicitly break chiral symmetry\footnote{In even spacetime dimensions we have chiral symmetry. In odd spacetime dimensions, the correct symmetry is parity.} to remove the unwanted fermion doublers~\cite{Nielsen:1980rz, Nielsen:1981xu}, leaving a single-flavor formulation. However, they have an additive mass renormalization that must be tuned and $O(a)$ discretization errors that must be improved~\cite{Sheikholeslami:1985ij}. This makes them simple in concept but costly to simulate, above all near the chiral limit~\cite{Gattringer:2010zz}. Staggered fermions, by contrast, preserve a remnant of chiral symmetry~\cite{Susskind:1976jm}. They are also cheaper to simulate, since they have fewer degrees of freedom per lattice site. However, they suffer from ``taste'' symmetry breaking~\cite{Golterman:1984cy, Sharatchandra:1981si}, where each flavor shows up as many species at finite lattice spacing. In the Euclidean Monte Carlo approach, this requires rooting or other methods to get the correct continuum limit~\cite{Sharpe:2006re, Kronfeld:2007ek, Bernard:2006zw}. In practice, Wilson-type actions are often favored for theoretical clarity and control over flavor content~\cite{Wilson:1974sk, Sheikholeslami:1985ij}, while staggered actions remain popular where cost matters most~\cite{Kogut:1974ag, Susskind:1976jm}.

\subsection{Hamiltonian Formulation}

Let $d$ be the number of spatial dimensions ($D=d+1$ spacetime dimensions). Consider the Hamiltonian for Dirac fermions interacting with an SU$(N)$ gauge field on a cubic lattice. One possible Hamiltonian comes from staggering the $n_D = 2^{\lfloor \frac{D}{2} \rfloor}$ fermion spinor component-fields across lattice sites:
\begin{widetext}
\begin{equation}
\label{eq:hamstag}
    H_\text{stag} = \sum_{\vec{s}\in \Lambda} \left[ \frac{1}{2a} \sum_{i=1}^{d} \left( \varphi_{s,i} \psi^\dag(\vec{s}+a\vec{e}_i) U(\vec{s},\vec{e}_i) \psi(\vec{s}) + \text{H.c.} \right) + (-1)^{s} m \psi^\dag(\vec{s}) \psi(\vec{s}) \right]
\end{equation}
where $\psi^\dag = (\psi_1^\dag, \dots, \psi_N^\dag)$. In this case, the components of $\psi^\dag$ are color fields $\psi_c^\dag$. This is the gauge-matter Hamiltonian for staggered fermions. Another Hamiltonian comes from perturbing the fermion field with a second derivative:
\begin{equation}
\label{eq:hamwils}
    H_W = \sum_{\vec{s}\in\Lambda} \left[ \frac{1}{2a} \sum_{i=1}^{d} \left( \bar{\psi}(\vec{s}+a\vec{e}_i) [i\gamma^i - r] U(\vec{s},\vec{e}_i) \psi(\vec{s}) + \text{H.c.} \right) + (m + \tfrac{rd}{a}) \bar{\psi}(\vec{s}) \psi(\vec{s}) \right]
\end{equation}
where $\bar{\psi} = \psi^\dag \gamma^0$. Here, the components of $\psi^\dag = (\psi_1^\dag, \dots, \psi_{n_D}^\dag)$ are spinor fields $\psi_\alpha^\dag = (\psi_{\alpha,1}^\dag, \dots, \psi_{\alpha,N}^\dag)$, which are composed of color fields $\psi_{\alpha,c}^\dag$. This is the gauge-matter Hamiltonian for Wilson fermions.
\end{widetext}
In both Hamiltonians, $a$ is the lattice spacing, $m$ is a mass parameter, and $\Lambda$ is the set of all lattice sites. $\vec{s}$ gives the coordinates for a site on the lattice, and $\{ \vec{e}_1,\dots,\vec{e}_d \}$ is the set of lattice unit vectors. In $H_\text{stag}$, $\varphi_{s,i}=\pm 1,\pm i$ is a component of $\gamma^i$, and $(-1)^s$ applies a negative sign if $\vec{s}$ is an odd site. In $H_W$, $r$ is the Wilson parameter.

Let $\mathbb{G}$ be a finite subgroup of SU$(N)$. The Hamiltonian is formulated in a fiducial $N$-dimensional faithful, irreducible representation $\mathcal{R}$ of $\mathbb{G}$. On each link $\ell(\vec{s},\vec{e}_i)$ we define the group element operator
\begin{equation}
    U_{cc'}(\vec{s},\vec{e}_i) = \sum_{g\in \mathbb{G}}D_{cc'}(g) |g\rangle\langle g|,
\end{equation}
where $D_{cc'}(g) \equiv D^\mathcal{R}_{cc'}(g)$ is the $N \times N$ matrix representation of the group element $g$, and $\ket{g}$ is the state of the gauge register that holds $g$. The indices $c,c'$ are called color indices.

The operators $\psi^\dag_{\alpha,c}$ and $\psi_{\alpha,c}$ create and annihilate fermions on a given site, respectively. Each fermion Hilbert space is spanned by the occupation number basis $\{ \ket{0},\ket{1} \}$. However, because fermionic operators anticommute, they are not simple tensor product operators and care must be taken when building interactions. While many solutions of varying computational efficiency exist~\cite{Jordan:1928wi,Verstraete:2005pn,Bravyi2002FermionicQC,Ballarin:2023jpd,Zohar:2018cwb,2016PhRvA..94c0301W,Chien:2026yjw}, throughout this paper we will use the Jordan-Wigner construction~\cite{Jordan:1928wi} to enforce anticommutativity. In this construction, $\psi$ is like a lowering operator, $\sigma^- = \ketbra{0}{1}$, and $\psi^\dag$ is like a raising operator, $\sigma^+ = \ketbra{1}{0}$.


\subsection{Diagonalizations}

To simulate this Hamiltonian, one can perform a series of block diagonalizations. The order of the diagonalizations is arbitrary, and we choose the following one:
\begin{equation*}
    \text{Color} \to \text{Spin} \to \text{Hopping}.
\end{equation*}
In what follows, we iteratively diagonalize these sectors through the color, spinor, and site subspaces.

The color diagonalization is straightforward. We define the SU$(N)$ transformation, $V_g$, that diagonalizes $D(g)$ to $\tilde{D}(g)$, which has eigenvalues conventionally ordered along its diagonal -- a group-dependent ordering that we call an ``eigenordering.'' Specifically,
\begin{equation}
    V_g D(g) V_g^\dagger = \tilde{D}(g)
    \label{eq:vgdiag}
\end{equation}
In this case the Dirac fields will be transformed
\begin{IEEEeqnarray*}{rCl}
    \psi^{\dagger}_{\alpha, c} & \to & \tilde{\psi}^{\dagger}_{\alpha, c} = \psi^{\dagger}_{\alpha, d} (V_{g}^\dagger)_{dc} \\
    \psi_{\beta, c'} & \to & \tilde{\psi}_{\beta, c'} = (V_{g})_{c'd'}\psi_{\beta, d'}. \yesnumber
\end{IEEEeqnarray*}
This leaves the hopping term -- dropping the projector $|g\rangle\langle g|$ -- in Eq.~\eqref{eq:hamstag} as
\begin{equation}
    \sum_{c=1}^{N} \varphi_{s, i} \tilde{\psi}^{\dagger}_{c}(\vec{s}+a\vec{e}_i) \tilde{D}_{cc}(g) \tilde{\psi}_{c}(\vec{s}) + \text{H.c.}
\end{equation}
and similar for Eq.~\eqref{eq:hamwils}.

The next step, for Wilson fermions, is to diagonalize the spin sector with a transformation $V_S(\vec{s}, i)$ of the Dirac fields, which is in SU(2) for $d=1,2$ and in SU(4) for $d=3$. It transforms the spinor components as
\begin{equation}
    \tilde{\psi}^{\dagger}_{\alpha, c} \to \phi_{\alpha, c}^\dagger =\tilde{\psi}_{\alpha', c}^{\dagger}(V_S^{\dagger}(\vec{s}, i))_{\alpha' \alpha}.
\end{equation}
This diagonalization is independent of $\mathbb{G}$. After this transformation, Eq.~\eqref{eq:hamwils} becomes
\begin{equation}
    \sum_{\alpha=1}^{n_D} \sum_{c=1}^N \phi^{\dagger}_{\alpha, c}(\vec{s} + a\vec{e}_i) [1-r\gamma^0]_{\alpha\alpha} \tilde{D}_{cc}(g) \phi_{\alpha, c}(\vec{s}) + \text{H.c.}
\end{equation}

\begin{figure}[H]
    \includegraphics[width=\linewidth]{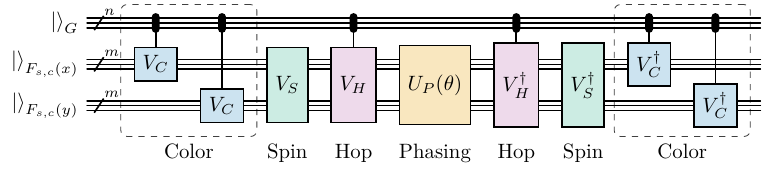}
    \caption{Diagonalization method for a group-agnostic fermionic hopping term for an LGT. The color ($V_C$), spin ($V_S$) and hopping ($V_H$) block diagonalize the Hamiltonian, and $U_P(\theta)$ applies the phase.}
    \label{fig:da_diagonalizer}
\end{figure}

These diagonalizations yield an easy to identify hopping term that, up to fermionic strings, is equivalent to an operator of the form:
\begin{equation}
    (\delta + i \gamma)\sigma^+(\vec{s} + a\vec{e}_i)\sigma^-(\vec{s}) + \text{H.c.}
\end{equation}
This can be diagonalized on its own but is dependent on the group register states, as the eigenvalues of $D(g)$ depend on $g$, therefore so do $\delta$ and $\gamma$. The final term needed is the one which applies the phasing on the hopping term. In total we show this procedure in Fig. \ref{fig:da_diagonalizer}.

\section{Fault-tolerant gates and resource scaling}
\label{sec:ftgates}

Before writing down the intermediate gates and discussing the fault-tolerant resource costs, we first break down dominating costs in a generic fault-tolerant simulation. The Eastin-Knill theorem is a no-go theorem that states a universal set of fault-tolerant gates cannot all be implemented transversally for a fixed error correcting code~\cite{Eastin_2009}. The typical method for the non-transversal gates, such as the T gate, is through a magic-state distillation and injection procedure~\cite{PhysRevA.71.022316,Gottesman:1999tea}. This uses a set of qubits as a factory to create increasingly accurate ``magic'' states that can be used to inject the T gate deterministically onto the working qubits. There are other novel methods of generating the non-transversal gates such as code-switching algorithms~\cite{Kubica:2014jue,Anderson:2014jvy,Bombin:2015tpp} and magic-state cultivation~\cite{Gidney:2024alh,Rosenfeld:2025xvf}, the latter already used in end-to-end resource estimates~\cite{Gidney:2025kie}. In practice, there is no reason both processes cannot be used.

\begin{figure}[H]
    \includegraphics[width=\linewidth]{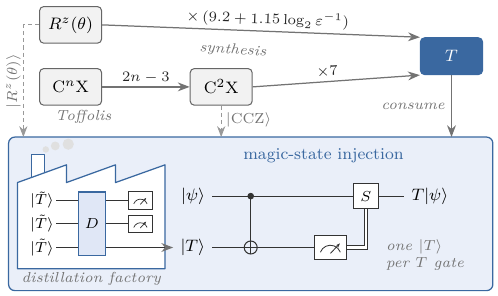}
    \caption{Reduction of the non-Clifford gates counted in this work to T gates. Dashed arrows mark direct injection of $\ket{\mathrm{CCZ}}$ or $\ket{R^z(\theta)}$ resource states, which we do not cost. The Toffoli count of 7 T gates is from Ref.~\cite{Amy:2013afl}, and the expected T count of a synthesized $R^z$ from Ref.~\cite{Bocharov:2014awg}.}
    \label{fig:magicresources}
\end{figure}

Code switching has since been made into concrete fault-tolerant protocols~\cite{Butt:2023gdu,Heussen:2024vtv}, demonstrated in experiment~\cite{Pogorelov:2024zvv}, and proposed as a low-overhead source of magic states~\cite{Daguerre:2024gjd}. Resource costs with code-switching are a novel idea that we leave for future work, but the general ideas remain the same. We count three non-Clifford resources in our circuits: T gates, $R^z$ rotations, and multicontrolled CNOTs (controlled on $n$ qubits -- denoted by C$^n$X, with C$^2$X being the Toffoli gate). See Fig. \ref{fig:magicresources} for an overview of their decompositions that we consider in this work. We reduce all of them to T gates, and denote the resulting T count of an operation $X$ by $\mathfrak{C}_X$, with a superscript $S$ or $W$ where it depends on staggered or Wilson fermions.

There are both ancilla-free and ancilla-necessary methods for decomposing $R^z$ into Clifford + T gates, which possess different scalings \cite{Ross:2014okw,gridsynth,Bocharov:2014awg,Morisaki:2025mwy,Bothe:2026lmu,Kliuchnikov:2022rqw}. There are also a variety of decompositions for C$^n$X gates that use different numbers of ancilla qubits and have different decomposition requirements~\cite{nielsen_chuang_2010,2019arXiv190401671B,PhysRevA.52.3457,Biswal:2019qoa,Vale:2023rui,Azevedo:2024udi,Gosset:2025rjo}. We construct a C$^n$X, with $n$ the number of controls, from a ladder of $2n-3$ Toffoli gates and $n-2$ clean ancilla qubits, prepared in and returned to $\ket{0}$ and therefore reusable. This is the construction of Fig.~4.10 of Ref.~\cite{nielsen_chuang_2010} with the last Toffoli acting directly on the target; the same Toffoli count can also be reached with a single clean ancilla~\cite{Khattar:2024pqa}. Unless stated otherwise, the ancillas in this work are clean. We write $\ket{0}_s$ (or $\ket{0}_{s_i}$) for one and $n_s$ for their number. This is the count used in the T-gate tables of Refs.~\cite{Gustafson:2023kvd,Gustafson:2024kym,Perez:2025cxl}, and it is lower than the $4(n-1)$ Toffolis quoted in Refs.~\cite{Gustafson:2022xdt,Perez:2025cxl}. We charge 7 T gates per Toffoli for both computation and uncomputation; measurement-based uncomputation of temporary ANDs~\cite{Jones:2012sro,Gidney:2018haa} would reduce each compute and uncompute pair to 4 T gates, and is left as a further optimization.

\section{Color Diagonalization}
\label{sec:gauge}

The color diagonalization can be written as a series of controlled rotations. From Fig. \ref{fig:da_diagonalizer}, the color diagonalizing operator can be decomposed as follows:
\begin{align}
    CV_C = \prod_{j=1}^{N_r} \bigg(\prod_{i=1}^{N_j} C\mathcal{V}_{C,j}(\theta_{j}(i))\bigg)
\end{align}
where $\theta_{j}(i)$ corresponds to the $i^\text{th}$ group-dependent value of the $j^\text{th}$ Euler angle. $N_r$ is the number of Euler angles for the corresponding SU($N$) finite subgroup, with $N_r=2$ for SU(2) and $N_r=8$ for SU(3). $N_j$ is the number of values the $j^\text{th}$ Euler angle can have.
The value of $N_j$ is roughly set by the number of conjugacy classes of $\mathbb{G}$.

\begin{figure}[H]
    \centering
    \includegraphics{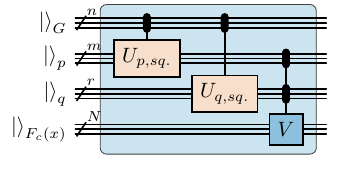}
    \caption{$CV_C$ for the fermionic sector. Each $g$ is mapped to its diagonalizing rotations, which are then controlled on to diagonalize the fermionic fields.}
    \label{fig:color_decomp_operator}
\end{figure}

In order to apply each of these suboperations efficiently, we use the circuit shown in Fig. \ref{fig:color_decomp_operator}. This circuit first computes the set of group elements, $g$, which all have the same angle $\theta_j(i)$.  This helps minimize the number of $R^z$ gates. This method is general for any finite U$(N)$ subgroup, but we focus on the primary cases of phenomenological interest, the finite subgroups of SU(2) and SU(3).

\subsection{SU(2) Finite Groups}

The group elements for the quaternion group, $\mathbb{Q}_8$, the binary tetrahedral group, $\mathbb{BT}$, and the binary octahedral group, $\mathbb{BO}$, can be written as the ordered product~\cite{Gustafson:2022xdt,Gustafson:2023kvd}
\begin{align}
\label{eq:gsu2}
    g = (-1)^{x_1}\mathbf{j}^{x_2}\mathbf{k}^{x_3}\mathbf{u}^{x_4 + 2x_5}\mathbf{t}^{x_6},
\end{align}
where
\begin{align}
    \mathbf{j}=&\begin{pmatrix} 0 & 1\\-1&0 \end{pmatrix}\qquad\mathbf{k}=\begin{pmatrix} i & 0\\0 &-i \end{pmatrix}\notag\\
    \mathbf{u}=&\frac{1}{2}\begin{pmatrix} -1 -i&-1+i\\1+i&-1+i \end{pmatrix}\quad\mathbf{t}=\frac{1}{\sqrt{2}}\begin{pmatrix} 1 & -i\\ -i & 1 \end{pmatrix}
\end{align}
($x_6 = 0$ for the $\mathbb{BT}$ and $x_4=x_5=x_6=0$ for $\mathbb{Q}_8$.) This is the presentation of Ref.~\cite{Gustafson:2023kvd} with $x_4\leftrightarrow x_5$; for $x_6=0$ it gives $\mathbb{BT}$, whose generators differ from those of Ref.~\cite{Gustafson:2022xdt} by a relabelling. At a high level, these finite subgroups uniformly cover the continuous group SU(2). While there is a fourth SU(2) subgroup that one can consider, the binary icosahedral group, $\mathbb{BI}$, we do not investigate it here as the remaining primitive gates and an ideal ordered product formula akin to Eq. (\ref{eq:gsu2}) are still missing in the literature.

The following SU(2) construction is meant to give intuition for where $\mathcal{V}_C$ comes from, and how a similar construction is made for SU(3). On each site, there are two color fermions per spinor component. Their color occupation number basis is $\{ \ket{00}, \ket{01}, \ket{10}, \ket{11} \} \equiv \{ 0,1 \}^{\otimes 2}$. (Below we suppress site labels and spinor indices.) Using the Jordan-Wigner transformation, define
\begin{IEEEeqnarray*}{rCr}
    \psi_1 & = & Z \otimes \sigma^- = \ketbra{00}{01} - \ketbra{10}{11} \\
    \psi_2 & = & \sigma^- \otimes I = \ketbra{00}{10} + \ketbra{01}{11} \yesnumber
    \label{eq:jw_su2}
\end{IEEEeqnarray*}
as color annihilation operators. After diagonalizing $D(g)$, the color operators are $\tilde{\psi}^\dag = \psi^\dag V_g^\dag$, where
\begin{equation}
    V_g^\dag = \begin{pmatrix}
        v_{11} & v_{12} \\
        v_{21} & v_{22}
    \end{pmatrix}
\end{equation}
has as its columns the eigenvectors of $D(g)$, and
\begin{equation}
    \tilde{\psi}_1^\dag = v_{11} \psi_1^\dag + v_{21} \psi_2^\dag \qquad \tilde{\psi}_2^\dag = v_{12} \psi_1^\dag + v_{22} \psi_2^\dag
    \label{eq:tilde_su2}
\end{equation}
Combining Eqs.~\eqref{eq:jw_su2} and \eqref{eq:tilde_su2}, and using $\det[V_g^\dag] = 1$, it is straightforward to check that
\begin{equation}
    \tilde{\psi}_1 = \ketbra{00}{\lambda_1} - \ketbra{\lambda_2}{11} \qquad \tilde{\psi}_2 = \ketbra{00}{\lambda_2} + \ketbra{\lambda_1}{11}
\end{equation}
where the following states have been used:
\begin{align}
    \ket{\lambda_1} = v_{11} \ket{01} + v_{21} \ket{10}\notag\\
    \ket{\lambda_2} = v_{12} \ket{01} + v_{22} \ket{10}
\end{align}
Thus, define $\mathcal{V}_g$ such that
\begin{align}
    \mathcal{V}_g \ket{00} = \ket{00} \qquad \mathcal{V}_g \ket{01} = \ket{\lambda_1} \notag\\
    \mathcal{V}_g \ket{10} = \ket{\lambda_2} \qquad \mathcal{V}_g \ket{11} = \ket{11}
\end{align}
and the following identities hold:
\begin{equation}
    \tilde{\psi}_c^\dag = \mathcal{V}_g \psi_c^\dag \mathcal{V}_g^\dag \qquad \tilde{\psi}_c = \mathcal{V}_g \psi_c \mathcal{V}_g^\dag
\end{equation}
for $c=1,2$. $\mathcal{V}_g$ is therefore an operator that mixes states in color occupation sectors. It acts trivially on the unoccupied and fully occupied sectors, but it mixes the singly occupied states with $V_g^\dag$.

The elements of $V_g^\dag$ can be parameterized by Euler angles, using the SU(2) decomposition $V_g^\dag = e^{-i\beta_g Z} e^{-i\theta_g Y} e^{-i\alpha_g Z}$. However, eigenvectors can always be rescaled. Specifically, $V_g^\dag \to V_g^\dag e^{i\alpha_g Z}$ can eliminate the $\alpha_g$ Euler angle. Thus, for SU(2) finite groups, the diagonalizing matrix for a given spin register subspace is
\begin{align}
\label{eq:vgsu2}
    \mathcal{V}_g = \begin{pmatrix}
        1 & 0 & 0 & 0\\
        0 & \cos(\theta_g) e^{-i\beta_g}& -\sin(\theta_g)e^{-i\beta_g } & 0\\
        0 & \sin(\theta_g)e^{i\beta_g} & \cos(\theta_g) e^{i\beta_g} & 0\\
        0 & 0 & 0 & 1
    \end{pmatrix}.
\end{align}

The angles $\theta_g$ and $\beta_g$ of all the group elements are listed in Tab. \ref{tab:su2angles} of App.~\ref{sec:su2map}. Besides multiples of $\pi/8$, $\theta_g$ takes the two values
\begin{align}
\label{eq:apm}
    a^\pm=\arctan\Big(\sqrt{2\pm\sqrt{3}}\Big).
\end{align} The principal problem here is writing down the controlled gates $U_{p,\rm sq.}$ and $U_{q,\rm sq.}$, which we bundle together and call $U_{\rm sq.}$. For this, we map the states $\ket{g}$ to binary polynomials corresponding to bitstrings, $p(\theta_g; \mathbb{G})$ and $q(\beta_g; \mathbb{G})$. The chosen mapping is provided in Tab.~\ref{tab:pregister_su2}. This encoding scheme is picked such that a few qubits identify the elements of the larger groups.

\begin{table}[H]
\caption{Mapping for the $p$ and $q$ ancilla registers corresponding to the $\theta_g$ and $\beta_g$ angles for the diagonalizing rotation.}
\label{tab:pregister_su2}\label{tab:qregister_su2}
\centering
\begin{tabular}{cccc}
\hline\hline
state & $\mathbb{Q}_8$ & $\mathbb{BT}$ & $\mathbb{BO}$\\\hline
$|000\rangle_p$ & $p(0;\mathbb{Q}_8)$ & $p(0;\mathbb{BT})$ & $p(0;\mathbb{BO})$\\
$|001\rangle_p$ & $p(\pi/4;\mathbb{Q}_8)$ & $p(\pi/4;\mathbb{BT})$ & $p(\pi/4;\mathbb{BO})$\\
$|010\rangle_p$ & $p(\pi/2;\mathbb{Q}_8)$ & $p(\pi/2;\mathbb{BT})$ & $p(\pi/2;\mathbb{BO})$\\
$|100\rangle_p$ & -& $p(a^+;\mathbb{BT})$ & $p(a^+;\mathbb{BO})$\\
$|101\rangle_p$ & -& $p(a^-;\mathbb{BT})$ & $p(a^-;\mathbb{BO})$\\
$|110\rangle_p$ & -& - & $p(\pi/8;\mathbb{BO})$\\
$|111\rangle_p$ & -& - & $p(3\pi/8;\mathbb{BO})$\\
\hline
$|000\rangle_q$ & $q(0;\mathbb{Q}_8)$ & $q(0;\mathbb{BT})$ & $q(0;\mathbb{BO})$\\
$|001\rangle_q$ & $q(\pi/4;\mathbb{Q}_8)$ & $q(\pi/4;\mathbb{BT})$ & $q(\pi/4;\mathbb{BO})$\\
$|010\rangle_q$ & $q(\pi/2;\mathbb{Q}_8)$ & $q(\pi/2;\mathbb{BT})$ & $q(\pi/2;\mathbb{BO})$\\
$|011\rangle_q$ & $q(-\pi/4;\mathbb{Q}_8)$ & $q(-\pi/4;\mathbb{BT})$ & $q(-\pi/4;\mathbb{BO})$\\
$|100\rangle_q$ & -& $q(\pi/8;\mathbb{BT})$ & $q(\pi/8;\mathbb{BO})$\\
$|101\rangle_q$ & - & $q(-\pi/8;\mathbb{BT})$ & $q(-\pi/8;\mathbb{BO})$\\
$|110\rangle_q$ & -& $q(3\pi/8;\mathbb{BT})$ & $q(3\pi/8;\mathbb{BO})$\\
$|111\rangle_q$ & -&  $q(-3\pi/8;\mathbb{BT})$ & $q(-3\pi/8;\mathbb{BO})$\\
\hline\hline
\end{tabular}
\end{table}

In practice, the angles of Tab.~\ref{tab:su2angles} can be mapped to a quantum register by the same process as the conjugacy class mapping of the trace gate in~\cite{Gustafson:2024kym}. Each bit of the registers $|p\rangle = |p_1...p_m\rangle$ and $|q\rangle = |q_1...q_r\rangle$ is a Boolean function of the bits $x_i$ of $\ket{g}$, and can be written as a binary polynomial. For the codes of Tab.~\ref{tab:pregister_su2}, these polynomials are given in App.~\ref{sec:su2map}. Built directly, each term of a polynomial would be one C$^n$X gate. Instead, we optimize the circuit of each register with the workflow of App.~\ref{sec:logic-simplification}. It minimizes the polynomials both as exclusive-OR sums of products and as XOR-AND graphs, computes each AND into an ancilla $\ket{0}_{s_i}$ with a Toffoli gate and uncomputes it after the outputs are written, and is free to relabel the codes of the register (App.~\ref{sec:relabel}).

We provide the quantum circuits for $U_{p,\rm sq.}$ and $U_{q,\rm sq.}$ of $\mathbb{Q}_8$ in Fig.~\ref{fig:q8squish}. These are the circuits we cost, after the ZX-calculus reduction of App.~\ref{sec:logic-simplification}, and their T counts are given in Eq.~\eqref{eq:su2_color_sqcosts}. The circuits for $\mathbb{BT}$ and $\mathbb{BO}$ are too large to show here, and they are available in the repository associated with this paper~\cite{Hidalgo:repo}.

\begin{figure}[H]
    \includegraphics[width=\linewidth]{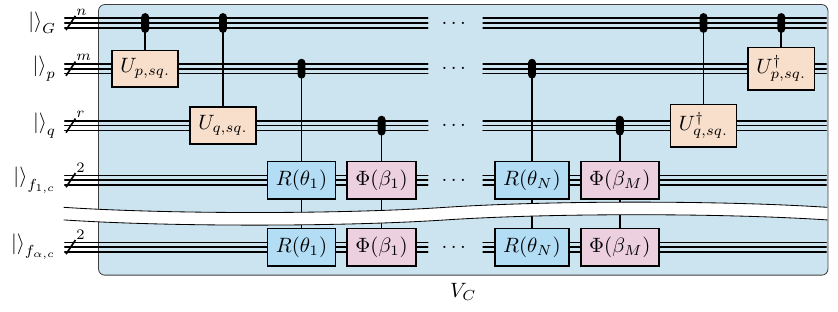}
    \includegraphics[width=\linewidth]{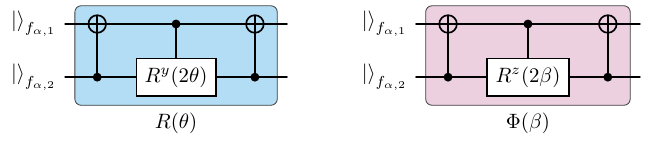}
    \caption{Top: the SU(2) color diagonalization $V_C$ for Wilson or staggered fermions, with $N$ and $M$ the numbers of values of $\theta$ and $\beta$. Bottom: circuits for $R(\theta)$ and $\Phi(\beta)$.}
    \label{fig:su2vg}
\end{figure}

\begin{figure*}[tbp]
    \centering
    \includegraphics[width=\textwidth]{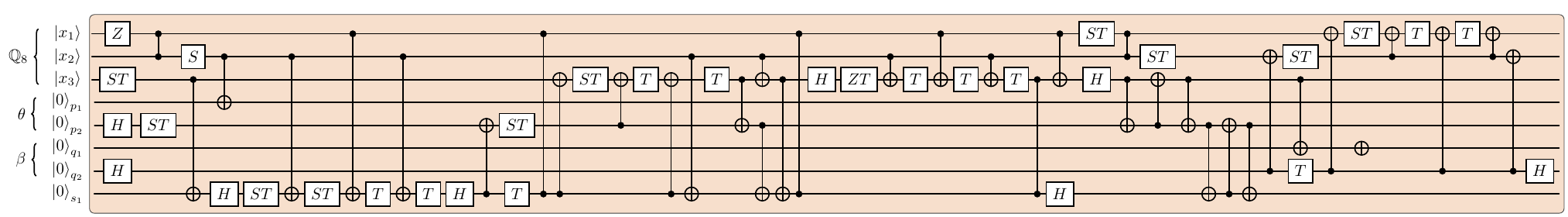}
    \caption{$U_{p,\rm sq.}$ ($\theta$) and $U_{q,\rm sq.}$ ($\beta$) for $\mathbb{Q}_8$, the circuits costed in Eq.~\eqref{eq:su2_color_sqcosts}, after the ZX reduction of App.~\ref{sec:logic-simplification}.}
    \label{fig:q8squish}
\end{figure*}

We encourage future work to study the trade-offs in the mapping and in these circuits, above all for the $\mathbb{BT}$ and $\mathbb{BO}$ squish operations. For example, one might trade a larger spacetime volume for fewer of the T gates that come from the C$^n$X gates.

Optimizing these squish circuits is hard: no efficient algorithm for exact minimization is known, and exact methods scale exponentially with the number of variables~\cite{sasao1993exact,sasao1993exact2,Stergiou:2004esop,Riener:2018esop}, so heuristics are used for larger functions~\cite{4145683,10.1145/988952.988971,mishchenko2001fast}. These circuits fall into a class of Boolean logic operations known as Exclusive-OR Sum-of-Products (ESOPs). They are an active area of research, often appearing in many types of black box oracles and reversible logic circuits in quantum computation \cite{Zheng:2025mhm,schmitt2019scaling,Soeken:2017ebx}. Exact minimization is only practical for functions of up to six variables~\cite{Gaidukov:2002esop} or with fewer than eight product terms~\cite{Stergiou:2004esop}, but some work has shown it may be possible to heuristically find good solutions for much larger systems \cite{schmitt2019scaling}. Machine learning has also been applied to T-count optimization: deep reinforcement learning in AlphaTensor-Quantum matches or improves on existing T-count optimizers for many benchmark circuits~\cite{Ruiz:2024boz}, and could be tried on the squish circuits.

In order to complete the color space rotation for the SU(2) finite subgroups, we need to apply the controlled rotations off of the $p,q$ ancilla registers. In this case, we can schematically represent the complete quantum circuit in a finite group-agnostic manner as shown in the top panel of Fig. \ref{fig:su2vg}. Meanwhile, the gates $R(\theta_a)$ and $\Phi(\beta_a)$ are given in the bottom panel of Fig. \ref{fig:su2vg}. In practice, we can compute the parity of the $p,q$ register on to another ancilla $\ket{0}_s$ to reduce the T gate cost for each diagonalizing rotation. For the SU(2) finite subgroups we investigated, the mapping to hardware has the following estimated T-gate costs, with $n_s=1$, 3, and 7 for $\mathbb{Q}_8$, $\mathbb{BT}$, and $\mathbb{BO}$:
\begin{align}
    \mathfrak{C}_{\rm squish}(\mathbb{Q}_8) =& {22}\notag\\
    \mathfrak{C}_{\rm squish}(\mathbb{BT}) =& {52}\notag\\
    \mathfrak{C}_{\rm squish}(\mathbb{BO}) =& {125}.
    \label{eq:su2_color_sqcosts}
\end{align}

Using \textsc{Qiskit} version 2.1.2 \cite{Javadi-Abhari:2024kbf}, we decompose the controlled $R(\theta)$ and $\Phi(\beta)$ of Fig.~\ref{fig:su2vg}. Each requires 4 CNOTs and 4 $R^z$ rotations when controlled on one ancilla. The null angle $\theta_g=\beta_g=0$ needs no rotation, so $\mathbb{Q}_8$, $\mathbb{BT}$, and $\mathbb{BO}$ need 5, 11, and 13 controlled rotations. In addition, each controlled rotation is controlled by a flag qubit that is set when the $p$ (or $q$) register holds the code of that angle. For a register of $w$ qubits, computing this flag into an ancilla $\ket{0}_s$ and uncomputing it after the rotation costs $2(w-1)$ Toffolis per nonzero angle value. With $w=2$ for $\mathbb{Q}_8$ and $w=3$ for $\mathbb{BT}$ and $\mathbb{BO}$, the flags cost 10, 44, and 52 Toffolis. This yields the following T gate costs, $\mathfrak{C}$, for $V_C$ for the three SU(2) finite subgroups we consider in this work:
\begin{align}
    \mathfrak{C}_{\rm rot}(\mathbb{Q}_8) = & 254 + {23} \log_2(1/\varepsilon) \notag\\
    \mathfrak{C}_{\rm rot}(\mathbb{BT}) = & 712.8 + {50.6} \log_2(1/\varepsilon) \notag\\
    \mathfrak{C}_{\rm rot}(\mathbb{BO}) = & 842.4 + {59.8} \log_2(1/\varepsilon).
    \label{eq:su2_color_rotcosts}
\end{align}
The full color diagonalization cost $\mathfrak{C}_{\mathcal{G}}(\mathbb{G})$ is the sum of Eqs.~\eqref{eq:su2_color_sqcosts} and \eqref{eq:su2_color_rotcosts}. With the base-angle codes of Sec.~\ref{sec:baseangles}, the values used in the resource estimates are those of Tab.~\ref{tab:fermion_costs}. The squish operations have to be applied to neighboring sites in the hopping term, which yields an extra factor of 2. These costs count each squish once: the $p,q$ registers are kept through the diagonal evolution and returned to $\ket{0}$ by the inverse squish in $V_C^\dagger$. Uncomputing them directly after the rotation would instead double the squish cost. These costs use one flag per nonzero angle value, and Sec.~\ref{sec:baseangles} reduces them with base-angle codes.


\subsection{SU(3) Finite Groups}

The finite groups of SU(3) that we consider in this work are the dihedral-like groups $\Delta(27)$ and $\Delta(54)$, and the crystallographic groups $\Sigma(36\times3)$, $\Sigma(72\times3)$, and $\Sigma(216\times3)$. Any element of these finite groups can be written as an ordered product of group elements akin to the SU(2) groups:
\begin{align}
    g = \omega^p C^q E^r V^{2s + t} X^u D^y
\end{align}
with fiducial representation for the elements 
\begin{align}
\label{eq:su3matrices}
    \omega &= e^{2\pi i / 3}, \quad
    C = \text{diag}(1, \omega, \omega^2), \quad
    D = \text{diag}(\epsilon, \epsilon, \epsilon\omega), \notag\\
    E &= \begin{pmatrix} 0 & 1 & 0\\0 & 0 & 1\\1 & 0 & 0\end{pmatrix},\;
    V = \frac{-i}{\sqrt{3}}\begin{pmatrix} 1 & 1 & 1\\1 & \omega & \omega^2\\1 & \omega^2 & \omega\end{pmatrix},\notag\\
    X &= \frac{-i}{\sqrt{3}}\begin{pmatrix} 1 & 1 & \omega^2\\1 & \omega & \omega\\\omega & 1 & \omega\end{pmatrix},
\end{align}
and $\epsilon = e^{4\pi i / 9}$. The indices span as follows: $0\leq p,q,r,y\leq 2$ and $0\leq s,t, u\leq 1$. The group $\Delta(27)$ has $s=t=u=y=0$, $\Delta(54)$ has $t=u=y=0$, $\Sigma(36\times3)$ has $y=u=0$, $\Sigma(72\times3)$ has $u=0$ and $\Sigma(216\times3)$ has all components free to vary.  Further details on these groups can be found in Refs.~\cite{Fairbairn:1964sga,Bovier:1980gc,Grimus:2010ak,Gustafson:2024kym,Perez:2025cxl,Gustafson:2026s216}.
In this work we map each 3-level index $p,q,r,y$ onto two qubits:
\begin{align}
    p = p_0 + 2 p_1 && q = q_0 + 2 q_1\notag\\
    r = r_0 + 2 r_1 && y = y_0 + 2 y_1
\end{align}
where $x_0 = x_1 = 1$ is a forbidden state for $x=\lbrace p,q,r,y\rbrace$. 

Just like with the SU(2) finite group cases, we need a matrix $\mathcal{V}_g$ that diagonalizes the group element $g$, embedded into the larger fermion color occupation Hilbert space. In SU(3), this is
\begin{equation}
\label{eq:vgsu3}
    \mathcal{V}_g =
    \begin{pmatrix}
        1 & 0 & 0 & 0 & 0 & 0 & 0 & 0 \\
        0 & v_{11} & v_{12} & 0 & v_{13} & 0 & 0 & 0 \\
        0 & v_{21} & v_{22} & 0 & v_{23} & 0 & 0 & 0 \\
        0 & 0 & 0 & v_{33}^* & 0 & -v_{32}^* & v_{31}^* & 0 \\
        0 & v_{31} & v_{32} & 0 & v_{33} & 0 & 0 & 0 \\
        0 & 0 & 0 & -v_{23}^* & 0 & v_{22}^* & -v_{21}^* & 0 \\
        0 & 0 & 0 & v_{13}^* & 0 & -v_{12}^* & v_{11}^* & 0 \\
        0 & 0 & 0 & 0 & 0 & 0 & 0 & 1
    \end{pmatrix}.
\end{equation}
which mixes the states in the one- and two-excitation sectors, independently, based on the $3 \times 3$ matrix
\begin{align}
    V_g^\dag = \begin{pmatrix}
        v_{11} & v_{12} & v_{13} \\
        v_{21} & v_{22} & v_{23} \\
        v_{31} & v_{32} & v_{33}
    \end{pmatrix}
\end{align}
The two-excitation block of $\mathcal{V}_g$ contains the complex conjugates $v_{ij}^*$ with alternating minus signs. These signs are a fermionic artifact, not an SU(3) one: they come from reordering the anticommuting creation operators of the two fermions. Scalar fields would therefore not have this type of mixing, but a slightly different one.
The elements of $V_g^\dag$ can be parameterized by Euler angles~\cite{byrd1997geometrysu3,2002JPhA...3510467T} with
\begin{align}
\label{eq:su3euler}
    V_g^\dag = e^{i\lambda_3 \phi_5} e^{i\lambda_2 \theta_3} e^{i\lambda_3 \phi_4} e^{i\lambda_5 \theta_1} e^{i\lambda_3 \phi_2} e^{i\lambda_2 \theta_2} e^{i\lambda_3 \phi_3} e^{i\lambda_8 \phi_1}
\end{align}
using the Gell-Mann matrices
\begin{align}
    \lambda_2 &= \begin{pmatrix} 0 & -i & 0 \\ i & 0 & 0 \\ 0 & 0 & 0 \end{pmatrix}&&
    \lambda_3 &= \begin{pmatrix} 1 & 0 & 0 \\ 0 & -1 & 0 \\ 0 & 0 & 0 \end{pmatrix}\notag\\
    \lambda_5& = \begin{pmatrix} 0 & 0 & -i \\ 0 & 0 & 0 \\ i & 0 & 0 \end{pmatrix}&&\lambda_8&= \frac{1}{\sqrt{3}} \begin{pmatrix} 1 & 0 & 0 \\ 0 & 1 & 0 \\ 0 & 0 & -2 \end{pmatrix}
\end{align}

As before, we map the group elements to the angles which diagonalize the matrices with their corresponding eigenordering. For all the SU(3) finite groups we find that we only need 6 angles, $\theta_1$, $\theta_2$, $\phi_2$, $\theta_3$, $\phi_4$, $\phi_5$ after rescaling the eigenvectors in $V_g^\dag$. In this case we need to construct 6 different mapping circuits for each of the angles. We provide each Euler angle, its state register, and minimal appearing groups in Tab.~\ref{tab:theta_mappings} of App.~\ref{sec:su3-map}. We also define a key set of Euler angles that appear there:
\begin{align}
\label{eq:angle_defs}
    \eta_1 =& \arccos\left( \frac{2\sin(\frac{2\pi}{9})}{\sqrt{9 + 6\sqrt{3}\cos(\frac{\pi}{18})}}\right)\notag\\
    \eta_2 =& \arccos\left( \frac{2\cos(\frac{\pi}{18})}{\sqrt{9 - 6\sqrt{3}\sin(\frac{\pi}{9})}}\right) \notag\\
    \eta_3 =& \arccos\left( \frac{2\cos(\frac{\pi}{18})}{\sqrt{9 + 6\sqrt{3}\cos(\frac{\pi}{18})}}\right)\notag\\
    \tau_i = & \arctan(2\cos(\frac{2^{i-1}\pi}{9}))\text{ with }i=1,2,3\notag\\
    \kappa_i = &\arccot(2\cos(\frac{2^{i-1}\pi}{9})) \text{ with }i=1,2,3. 
\end{align}

We denote the polynomial functions for SU(3) groups as $F_q({\lbrace \theta_i,\phi_j\rbrace}; \mathbb{G})$, where the subscript $q$ indicates the qubit and the arguments of the function indicate the corresponding angle, angle value, and finite group.

The circuits which provide these sets of diagonalizations are available in the GitHub repository associated with this paper~\cite{Hidalgo:repo}. The T counts of the optimized circuits are given in Tab.~\ref{tab:su3squishcosts}. These circuits were obtained with the workflow of App.~\ref{sec:logic-simplification}, in which the codes of each register can be relabeled as listed in App.~\ref{sec:relabel}.

\begin{table}[H]
\caption{T counts of the optimized gates that compute each SU(3) angle register. $n_s$ is the largest over the circuits.}
\label{tab:su3squishcosts}
\centering
\begin{tabular}{ccccccc|cc}
\hline\hline 
Group & $\theta_1$ & $\theta_2$ & $\theta_3$ & $\phi_2$ & $\phi_4$ & $\phi_5$ & $\mathfrak{C}_{\rm squish}$ & $n_s$\\\hline
$\Delta(27)$ & 23 & 23 & 31 & 16 & 31 & 55 & 179 & 3\\
$\Delta(54)$ & 69 & 37 & 68 & 50 & 235 & 252 & 711 & 27\\
$\Sigma(36\times3)$ & 315 & 381 & 225 & 442 & 588 & 449 & 2400 & 37\\
$\Sigma(72\times3)$ & 526 & 689 & 651 & 1047 & 1200 & 1131 & 5244 & 86\\
$\Sigma(216\times3)$ & 2716 & 2471 & 2573 & 3208 & 3070 & 3065 & 17103 & 203\\\hline\hline 
\end{tabular}
\end{table}

\begin{figure}[H]
    \includegraphics[width=\linewidth]{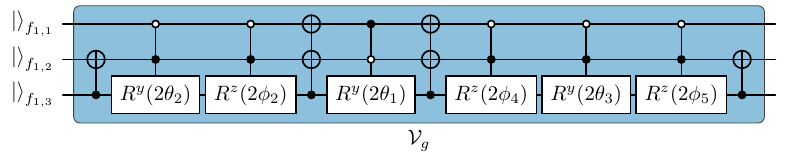}
    \caption{The SU(3) diagonalizer $\mathcal{V}_g$ for a single spin register. Each rotation is controlled on the ancilla register of its angle.}
    \label{fig:su3spincolordiag}
\end{figure}

The next step is to apply the various SU(3) rotations on the fermionic color subregister. The operator that does this rotation on a given fermionic spin state is provided in Fig. \ref{fig:su3spincolordiag}.

The next step involves the controlled rotations on the various registers for the angles. We can build each of the controlled rotations by computing the net control from the angle register and the fermionic indices. The precompute for the fermionic indices onto a scratch register requires 4 Toffolis, while the number of Toffolis depends on the angle register sizes for the $\theta$'s and $\phi$'s.

The final component we need to determine is the number of rotations. The number of unique transformations needed is enumerated in Tab.~\ref{tab:su3gaugerots}. Each nonzero angle value needs two $R^z$ rotations, while the zero angle needs none. Thus, the number of rotations is $2N_{\neq0}$ with $N_{\neq0}$ the number of nonzero values (last column of Tab.~\ref{tab:su3gaugerots}). This is not too problematic as it scales logarithmically with group size and linearly with the number of encoding qubits for the gauge register. This means that the T gate cost from rotations alone in the circuit of Fig. \ref{fig:su3spincolordiag} is 
\begin{align}
    \mathfrak{C}_{\rm rot}(\Delta(27)) =& 533.6 + 66.7\log_2(1/\varepsilon)\notag\\
    \mathfrak{C}_{\rm rot}(\Delta(54)) =& 1085.6 + 135.7\log_2(1/\varepsilon)\notag\\
    \mathfrak{C}_{\rm rot}(\Sigma(36\times3)) =& 1398.4 + 174.8\log_2(1/\varepsilon)\notag\\
    \mathfrak{C}_{\rm rot}(\Sigma(72\times3)) =& 1582.4 + 197.8\log_2(1/\varepsilon)\notag\\
    \mathfrak{C}_{\rm rot}(\Sigma(216\times3)) =& 2392 + 299\log_2(1/\varepsilon).
\end{align}
There is an additional overhead of building the extra parity states from the scratch angle registers. This involves taking the parity string on the angle register, $\ket{b_1\cdots b_w}$, and computing that bitstring to a single $|1\rangle$ on an additional ancilla. Each flag is the AND of the $w$ qubits of the angle register and the fermionic scratch qubit. This requires $w$ Toffolis to compute and $w$ Toffolis to uncompute, so each nonzero angle costs $2w$ Toffolis. Here $w$ is the number of qubits of the register that the group uses. For example, $\phi_5$ needs $w=3$ for $\Delta(27)$ and $w=4$ for $\Delta(54)$ through $\Sigma(72\times3)$, since only the $\Sigma(216\times3)$ values require the fifth qubit. The resulting costs are given in Tab.~\ref{tab:su3flagcomp}. In total this allows us to write down the complete costs for the color degree of freedom diagonalization:
\begin{align}
    \mathfrak{C}_{\mathcal{G}}(\Delta(27)) =& 1972.6 + 66.7\log_2(1/\varepsilon)\notag\\
    \mathfrak{C}_{\mathcal{G}}(\Delta(54)) =& 5436.6 + 135.7\log_2(1/\varepsilon)\notag\\
    \mathfrak{C}_{\mathcal{G}}(\Sigma(36\times3)) =& 8698.4 + 174.8\log_2(1/\varepsilon)\notag\\
    \mathfrak{C}_{\mathcal{G}}(\Sigma(72\times3)) =& 12524.4 + 197.8\log_2(1/\varepsilon)\notag\\
    \mathfrak{C}_{\mathcal{G}}(\Sigma(216\times3)) =& 28693 + 299\log_2(1/\varepsilon).
\end{align}
These costs use one controlled rotation and one flag per nonzero angle value. In Sec.~\ref{sec:baseangles} we reduce them with base-angle codes.

\begin{table}[H]
\caption{Number of unique angle rotations for the SU(3) finite subgroups.}
\label{tab:su3gaugerots}
\centering
\begin{tabular}{ccccccccc}
\hline\hline Group & $N_{\theta_1}$ & $N_{\theta_2}$ & $N_{\theta_3}$ & $N_{\phi_2}$ & $N_{\phi_4}$ & $N_{\phi_5}$ & $N_{\rm{angles}}$ & $N_{\neq0}$ \\\hline
$\Delta(27)$ & 3 & 3 & 3&10&8&8&35&29\\
$\Delta(54)$ & 4 & 3& 3&22&18&15&65&59\\
$\Sigma(36 \times3)$ & 8& 7&7&22&23&15&82&76\\
$\Sigma(72\times 3)$ & 8& 7&7&25&30&15&92&86\\
$\Sigma(216\times 3)$ & 13&19&15&30&34&25&136&130\\\hline\hline 
\end{tabular}
\end{table}

\begin{table}[H]
\caption{Toffoli costs for the rotations that comprise the SU(3) diagonalizing rotations.}
\label{tab:su3flagcomp}
\centering
\begin{tabular}{ccccccc|c}
\hline\hline
Group & $\theta_1$ & $\theta_2$ & $\theta_3$ & $\phi_2$ & $\phi_4$ & $\phi_5$ & Total Toffoli\\\hline 
$\Delta(27)$ & 8 & 8 & 8 & 72 & 42 & 42 & 180\\
$\Delta(54)$ & 12 & 8 & 8 & 210 & 170 & 112 & 520\\
$\Sigma(36\times3)$ & 42 & 36 & 36 & 210 & 264 & 112 & 700\\
$\Sigma(72\times3)$ & 42 & 36 & 36 & 240 & 348 & 112 & 814\\
$\Sigma(216\times3)$ & 96 & 180 & 112 & 290 & 396 & 240 & 1314\\\hline\hline 
    \end{tabular}
\end{table}

\subsection{Base-angle rotation codes}
\label{sec:baseangles}

In the constructions above, each nonzero value of an angle has its own controlled rotation, which is fired by a flag computed from the angle register. This is not necessary, since rotations about one axis add. Suppose every value $v$ of an angle can be written as the sum of a subset $S_v$ of a small set of base angles $B=\{b_1,\dots,b_{N_B}\}$, modulo $2\pi$ so that the sign of $V_g$ is kept. Then the squish circuit can write the indicator bits of $S_v$ to the angle register instead of a code for $v$. Bit $j$ controls a rotation by $b_j$ directly, and the rotation stage needs $N_B$ controlled rotations instead of one per nonzero value. The zero value maps to the empty subset, so it still needs no rotation.

For each angle we search for the smallest set of base angles. All values of $\phi_2$, $\phi_4$, and $\phi_5$ are multiples of $\pi/36$ for every group, so the binary sets $\{2^j\pi/36\}_{j=0}^{6}$ for $\phi_2$ and $\{2^j\pi/18\}_{j=0}^{5}$ for $\phi_4$ and $\phi_5$ cover them. This replaces up to 33 rotations by 6 or 7. The $\theta$ values are built from a few irrational angles, and the gain is smaller. For the SU(2) groups and $\Delta(27)$ and $\Delta(54)$, two to four base angles suffice for each angle. For $\theta_1$ and $\theta_2$ of $\Sigma(36\times3)$ and $\Sigma(72\times3)$, and for all three $\theta$'s of $\Sigma(216\times3)$, we use the per-value code because no reduction was found.

The base-angle code changes the truth table of each squish circuit, so we synthesized these circuits again with the workflow of App.~\ref{sec:logic-simplification}. The squish circuits cost somewhat more, while the flags largely disappear. For SU(2), each rotation is controlled on a single bit and needs no flag. For SU(3), the bit must still be combined with the fermionic scratch qubit, which costs 2 Toffolis per base angle. The resulting rotation counts and squish and flag costs are given in Tab.~\ref{tab:basiscosts}. At $\varepsilon=10^{-10}$ the color diagonalization is cheaper by a factor of $1.3$--$2.7$ than with one flag per value, and the staggered link cost by a factor of $1.2$--$1.8$. These are the costs $\mathfrak{C}_{\mathcal{G}}(\mathbb{G})$ that we use in the resource estimates of Sec.~\ref{sec:resources}.

\begin{table}
\caption{Color diagonalization with base-angle codes. Each entry compares one flag per nonzero angle value ($\to$) base-angle codes: the number of controlled rotations, the T count of the squish circuits, and the Toffolis for the flags. The resulting $\mathfrak{C}_{\mathcal{G}}(\mathbb{G})$ are listed in Tab.~\ref{tab:fermion_costs}. $n_s$ is the largest over the squish circuits.}
\label{tab:basiscosts}
\centering
\setlength{\tabcolsep}{2.0pt}
\begin{tabular}{c|ccc|c}
\hline\hline
Group & $N_{\neq0}\to N_B$ & Squish & Toffoli & $n_s$\\\hline
$\mathbb{Q}_8$ & $5\to4$ & $22\to26$ & $10\to0$ & 1\\
$\mathbb{BT}$ & $11\to6$ & $52\to86$ & $44\to0$ & 5\\
$\mathbb{BO}$ & $13\to7$ & $125\to281$ & $52\to0$ & 11\\\hline
$\Delta(27)$ & $29\to18$ & $179\to199$ & $180\to36$ & 5\\
$\Delta(54)$ & $59\to26$ & $711\to822$ & $520\to52$ & 31\\
$\Sigma(36\times3)$ & $76\to36$ & $2400\to3124$ & $700\to124$ & 47\\
$\Sigma(72\times3)$ & $86\to36$ & $5244\to5708$ & $814\to124$ & 86\\
$\Sigma(216\times3)$ & $130\to63$ & $17103\to18778$ & $1314\to426$ & 251\\
\hline\hline
\end{tabular}
\end{table}

\section{Spin Diagonalization}
\label{sec:spin}

\subsection{Staggered}
\label{sec:staggered}

\begin{figure}[H]
    \includegraphics[width=\linewidth]{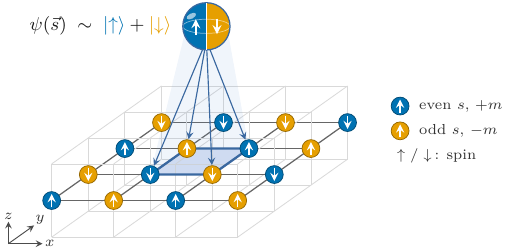}
    \caption{Staggered fermions on a constant-$z$ slice of a three-dimensional lattice. Each site holds one fermionic mode, and the components of the continuum spinor $\psi(\vec{s})$ are spread over the sites of an elementary face (highlighted).}
    \label{fig:staggered_map}
\end{figure}

Staggered fermions have only one spinor component defined per site. For example, in $1d$ the Dirac spinor components are spread over neighboring sites, over the local square in $2d$, and over a cube in $3d$. We provide a graphical depiction of this for $3d$ in Fig. \ref{fig:staggered_map}. As a result, there are several degenerate and non-interacting copies of the model, which allows us to reduce the local fermionic Hilbert space on a given site to contain only the color degrees of freedom. Therefore, $V_S$ in Fig. \ref{fig:da_diagonalizer} is the identity and we only need to care about the color diagonalization.

\subsection{Wilson}
\label{sec:wilson}

\begin{figure}[H]
    \includegraphics[width=\linewidth]{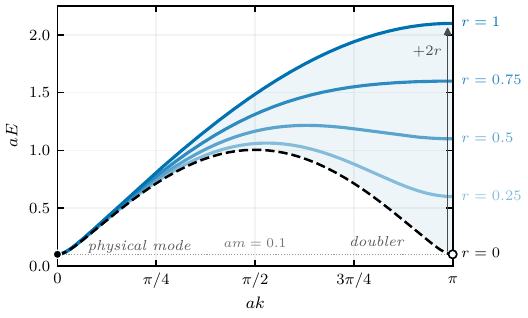}
    \caption{Dispersion relation of a free Wilson fermion in one spatial dimension, $(aE)^2=\sin^2(ak)+[am+2r\sin^2(ak/2)]^2$, for $am=0.1$ and Wilson parameters from $r=0$ (na\"ive, dashed) to $r=1$.}
    \label{fig:wilsonlift}
\end{figure}

Wilson fermions modify the na\"ive free fermion theory with a Laplacian term, which vanishes for $a \to 0$:
\begin{equation}
    H_W \supset -\frac{ar}{2} \int d^dx \ \bar{\psi} \Delta \psi.
\end{equation}
This is called the Wilson term and it contains the Wilson parameter $r>0$. On the lattice, the Wilson term changes the dispersion relation. For example in $d=3$,
\begin{IEEEeqnarray*}{rCl}
    E^2 & = & \frac{1}{a^2} \sum_{i=1}^{3} \sin^2(ak^i) + m^2 \yesnumber \\
    & \to & \frac{1}{a^2} \sum_{i=1}^{3} \sin^2(ak^i) + \left( m + \frac{2r}{a} \sum_{i=1}^{3} \sin^2\left( \frac{ak^i}{2} \right) \right)^2
\end{IEEEeqnarray*}
The high-momentum, low-energy excitations that were the doublers at $k^i=\frac{\pi}{a}$ are therefore pushed off. This removal of doublers breaks chiral symmetry. This ``lifting'' of the degeneracy is illustrated in Fig. \ref{fig:wilsonlift}.

The direct encoding of Wilson fermions is dependent on the number of dimensions. For 1 and 2 spatial dimensions this only requires 2 fermionic degrees of freedom per color index, while for 3 spatial dimensions we require 4 fermions per color index. Additionally the transformations that diagonalize spin components have modified structures for SU(2) versus SU(3) finite groups. 
In our constructions, we use the gamma matrices
\begin{equation}
    \gamma^0 = \begin{pmatrix} 1 & 0 \\ 0 & -1 \end{pmatrix}~\gamma^1 = \begin{pmatrix} 0 & 1 \\ -1 & 0 \end{pmatrix}~\gamma^2 = \begin{pmatrix} 0 & -i \\ -i & 0 \end{pmatrix}
\end{equation}
for $1d$ and $2d$, and $\gamma^0=\mathrm{diag}(1,1,-1,-1)$ with
\begin{IEEEeqnarray*}{rCl}
    \gamma^1 = \begin{pmatrix} 0 & 0 & 0 & 1 \\ 0 & 0 & 1 & 0 \\ 0 & -1 & 0 & 0 \\ -1 & 0 & 0 & 0 \end{pmatrix} & \quad & \gamma^2 = \begin{pmatrix} 0 & 0 & 0 & -i \\ 0 & 0 & i & 0 \\ 0 & i & 0 & 0 \\ -i & 0 & 0 & 0 \end{pmatrix} \\
    \gamma^3 = \begin{pmatrix} 0 & 0 & 1 & 0 \\ 0 & 0 & 0 & -1 \\ -1 & 0 & 0 & 0 \\ 0 & 1 & 0 & 0 \end{pmatrix} & \quad & \gamma^4 = \begin{pmatrix} 0 & 0 & i & 0 \\ 0 & 0 & 0 & i \\ i & 0 & 0 & 0 \\ 0 & i & 0 & 0 \end{pmatrix} \yesnumber
\end{IEEEeqnarray*}
for $3d$ and $4d$.

Recall that the Wilson Hamiltonian contains
\begin{IEEEeqnarray*}{rCl}
    H_W & \supset & \psi^\dag(\vec{s}+a\vec{e}_i) \gamma^0 [i\gamma^i-r] D(g) \psi(\vec{s}) \\
    & + & \psi^\dag(\vec{s}) [i\gamma^i-r] \gamma^0 D^\dag(g) \psi(\vec{s}+a\vec{e}_i) \yesnumber
\end{IEEEeqnarray*}
In addition to using $V_g$ to diagonalize $D(g)$, and therefore color space, it will be convenient to also diagonalize spinor space. The matrix $i\gamma^i-r$ is Hermitian, so it can be diagonalized. In particular,
\begin{equation}
\label{eq:spinordiagonalizer}
    i\gamma^i-r = W_+^i [\gamma^0-r] W_+^{i\dag} \qquad W_\pm^i = \frac{\gamma^0 \pm i\gamma^i}{\sqrt{2}}
\end{equation}
The matrix $W_\pm^i$ is unitary. However, it may not have $\det W^i_\pm=1$. For example, in $2d$, $\det[W_\pm^i] = -1$. To use these matrices in our quantum circuits, we perform simple unitary transformations on $W_\pm^i$ so that they are SU(2) and SU(4) matrices that admit convenient Euler angle decompositions. In particular, the columns of $W_+^i$ are eigenvectors of $i\gamma^i-r$, and they can be rescaled by complex phases. Therefore, we will take $W_\pm^i \to W_\pm^i M$ for some diagonal unitary matrix $M$, which commutes with $\gamma^0$.

Using $\gamma^0 W_\pm^i \gamma^0 = W_\mp^i$, the Hamiltonian becomes
\begin{IEEEeqnarray*}{rCl}
    H_W & \supset & \hat{\psi}^\dag(\vec{s}+a\vec{e}_i) [1-r\gamma^0] D(g) \hat{\psi}(\vec{s}) \\
    & + & \hat{\psi}^\dag(\vec{s}) [1-r\gamma^0] D^\dag(g) \hat{\psi}(\vec{s}+a\vec{e}_i) \yesnumber
\end{IEEEeqnarray*}
after spinor diagonalization. Here, $\hat{\psi}^\dag_{\alpha,c}(\vec{s}) = \psi^\dag_{\beta,c}(\vec{s}) (W^i_+)_{\beta\alpha}$ and $\hat{\psi}^\dag_{\alpha,c}(\vec{s}+a\vec{e}_i) = \psi^\dag_{\beta,c}(\vec{s}+a\vec{e}_i) (W^i_-)_{\beta\alpha}$. For a given color index $c$, it is possible to find a unitary transformation $\mathcal{W}_{c\pm}^i$ such that
\begin{align}
    \mathcal{W}_{c\pm}^i \psi^\dag_{\alpha,c} \mathcal{W}_{c\pm}^{i\dag} = &\hat{\psi}^\dag_{\alpha,c} \notag\\
    \mathcal{W}_{c'\pm}^i \psi^\dag_{\alpha,c} \mathcal{W}_{c'\pm}^{i\dag} = &\psi^\dag_{\alpha,c}&
    c' \neq& c.
\end{align}
The $\mathcal{W}$ operators enact SU(2) or SU(4) $W_\pm^i$ transformations on different spinor/color sectors of the occupation number basis at a site. We give tables of the Euler angles for the SU(2) matrices and the SU(4) matrices in Tab.~\ref{tab:12spinor_angles} and Tab.~\ref{tab:34spinor_angles}, respectively. It is a product of $\mathcal{W}_c$ operators that comprise $V_S$.

\begin{table}[H]
    \caption{Euler angles of the SU(2) matrices $W_\pm^i$ in $V_S$ for $d=1,2$ (circuits $\mathcal{W}$ in Fig.~\ref{fig:wsu2_1d}). Each matrix is $i W_\pm^i$ with $W_\pm^i$ of Eq.~\eqref{eq:spinordiagonalizer} and the gamma matrices of this section, so that its determinant is 1.}
    \label{tab:12spinor_angles}
    \centering
    \begin{tabular}{c|ccc}
    \hline\hline
    $W$ Matrix & $\alpha$ & $\varphi$ & $R^{x,y}$ \\
    \hline
    $iW_\pm^1$ & $\mp\frac{\pi}{2}$ & $\pi$ & $R^x$ \\
    $iW_\pm^2$ & $\mp\frac{\pi}{2}$ & $\pi$ & $R^y$ \\
    \hline\hline
    \end{tabular}
\end{table}

We first work through SU(2), which gives intuition for what $\mathcal{W}$ does and for how it is constructed in higher dimensions and for SU(3). We begin with $d=1,2$, where the spinor has two components. On each site there are four fermions of different colors and spinor components. Their occupation number basis is $\{ 0,1 \}^{\otimes 4}$.
(For the remaining discussion, site labels will be suppressed.) In the circuits below, the qubit $f_{\alpha,c}$ holds the occupation of the mode with spinor index $\alpha$ and color $c$. Using the Jordan-Wigner transformation, define
\begin{IEEEeqnarray*}{rCl}
    \psi_{1,1}^\dag & = & Z_1 \otimes Z_2 \otimes Z_3 \otimes \sigma^+_4 \\ 
    \psi_{1,2}^\dag & = & Z_1 \otimes Z_2 \otimes \sigma^+_3 \otimes I_4 \\
    \psi_{2,1}^\dag & = & Z_1 \otimes \sigma^+_2 \otimes I_3 \otimes I_4 \\
    \psi_{2,2}^\dag & = & \sigma^+_1 \otimes I_2 \otimes I_3 \otimes I_4 \yesnumber
\end{IEEEeqnarray*}

\begin{table}[H]
    \caption{Euler angles of the SU(4) matrices $W_\pm^i$ in $V_S$ for $d=3,4$ (circuits $\mathcal{W}$ in Figs.~\ref{fig:Wsu2_2d} and \ref{fig:su3wilson34d}). Each matrix is $W_\pm^i$ of Eq.~\eqref{eq:spinordiagonalizer} with the gamma matrices of this section, times the diagonal phase shown, so that its determinant is 1.}
    \label{tab:34spinor_angles}
    \centering
    \setlength{\tabcolsep}{2.5pt}
    \setlength{\arraycolsep}{3pt}
    \begin{tabular}{c|ccccccc}
    \hline\hline
    $W$ Matrix & $\theta_1$ & $\theta_2$ & $\theta_3$ & $\theta_4$ & $\theta_5$ & $\theta_6$ & $\phi_7$ \\
    \hline
    \begin{tabular}{@{}c@{}}$W_\pm^1$\\ \scriptsize$\times\mathrm{diag}(i,-i,-1,-1)$\end{tabular} & $\pi$ & $\pm\frac{\pi}{2}$ & $\pi$ & $\pm\frac{\pi}{2}$ & 0 & 0 & $-\pi$ \\
    \begin{tabular}{@{}c@{}}$W_\pm^2$\\ \scriptsize$\times\mathrm{diag}(1,1,-1,-1)$\end{tabular} & $\pi$ & $\pm\frac{\pi}{2}$ & $\pi$ & $\pm\frac{\pi}{2}$ & 0 & 0 & $2\pi$ \\
    \begin{tabular}{@{}c@{}}$W_\pm^3$\\ \scriptsize$\times\mathrm{diag}(-i,i,-1,-1)$\end{tabular} & 0 & $\pm\frac{\pi}{2}$ & $\pi$ & $\pm\frac{\pi}{2}$ & 0 & $\pi$ & $-\pi$ \\
    \begin{tabular}{@{}c@{}}$W_\pm^4$\\ \scriptsize$\times\mathrm{diag}(1,1,-1,-1)$\end{tabular} & 0 & $\pm\frac{\pi}{2}$ & $\pi$ & $\pm\frac{\pi}{2}$ & 0 & $\pi$ & $2\pi$ \\
    \hline\hline
    \end{tabular}
\end{table}

\begin{figure}[H]
    \centering
    \includegraphics{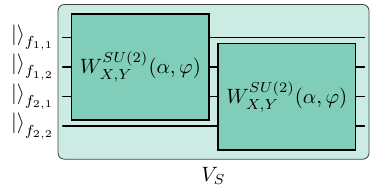}
    \includegraphics{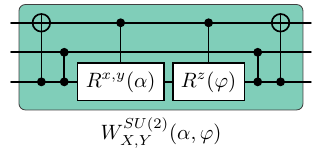}
	\caption{$V_S$ for SU(2) Wilson fermions in $d=1,2$. Top: the two blocks combined into $V_S$. Bottom: the phased Givens rotation within one subregister. $R^x$ or $R^y$ is chosen by the direction of the hopping term.}
    \label{fig:wsu2_1d}
\end{figure}

\noindent After diagonalizing $i\gamma^i-r$, the creation operators are
\begin{IEEEeqnarray*}{rCl}
    \hat{\psi}_{1,1}^\dag & = & w_{11} \psi_{1,1}^\dag + w_{21} \psi_{2,1}^\dag \\
    \hat{\psi}_{1,2}^\dag & = & w_{11} \psi_{1,2}^\dag + w_{21} \psi_{2,2}^\dag \\
    \hat{\psi}_{2,1}^\dag & = & w_{12} \psi_{1,1}^\dag + w_{22} \psi_{2,1}^\dag \\
    \hat{\psi}_{2,2}^\dag & = & w_{12} \psi_{1,2}^\dag + w_{22} \psi_{2,2}^\dag \yesnumber
    \label{eq:trans_su2_1d_ops}
\end{IEEEeqnarray*}
with
\begin{equation}
    W_\pm^i = \begin{pmatrix} w_{11} & w_{12} \\ w_{21} & w_{22} \end{pmatrix}
\end{equation}
After writing Eq.~\eqref{eq:trans_su2_1d_ops} in the computational basis and combining like terms, one identifies operators such as $(w_{11} \ket{0001} + w_{21} \ket{0100}) \bra{0000}$ in $\hat{\psi}_{1,1}^\dag$. Here, $w_{11} \ket{0001} + w_{21} \ket{0100} = \mathcal{W}_1^i \ket{0001}$ is a superposition of color 1 on both spinors. In general, $\mathcal{W}_1^i$ mixes pairs of states $\ket{a0b1}$ and $\ket{a1b0}$ for $a,b=0,1$. Meanwhile, $\mathcal{W}_2^i$ mixes $\ket{0a1b}$ and $\ket{1a0b}$. We provide quantum circuits for $\mathcal{W}_{1}$ and $\mathcal{W}_2$, which make use of the Euler angle decomposition $W_\pm^i = e^{-i \alpha Z} e^{-i \varphi Y}$, in Fig. \ref{fig:wsu2_1d}.

\begin{figure}
    \centering
    \includegraphics[width=0.75\linewidth]{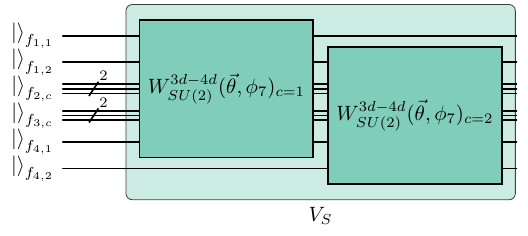}
	\caption{Full spinor diagonalization for SU(2) Wilson fermions in $d=3,4$, built from the $W^{3d-4d}_{SU(2)}(\vec{\theta},\phi_7)_c$ of Fig.~\ref{fig:Wsu2_2d}.}
    \label{fig:Wsu2_34d_full}
\end{figure}

\begin{figure*}
    \centering
    \includegraphics[width=\textwidth]{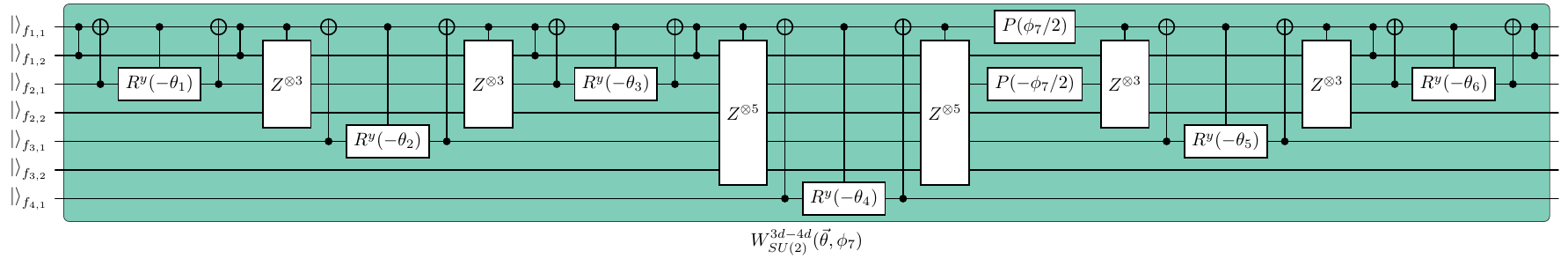}
	\caption{The circuit $W^{3d-4d}_{SU(2)}(\vec{\theta},\phi_7)$. Controlled $Z^{\otimes k}$ gates handle the fermionic anticommutation relations. The full spinor diagonalization is shown in Fig.~\ref{fig:Wsu2_34d_full}.}
    \label{fig:Wsu2_2d}
\end{figure*}

In $d=3,4$, the spinor has four components, and so on each site there are now eight fermions for different colors and spinor components. Their occupation number basis is $\{ 0,1 \}^{\otimes 8}$. The equivalent version of $W_{\pm}^i$ above is
\begin{align}
W_\pm^i = \begin{pmatrix} w_{11} & w_{12} & w_{13} & w_{14} \\ w_{21} & w_{22} & w_{23} & w_{24} \\ w_{31} & w_{32} & w_{33} & w_{34} \\ w_{41} & w_{42} & w_{43} & w_{44} \end{pmatrix}
\end{align}
These are the matrices shown in Tab.~\ref{tab:34spinor_angles}, and correspond to SU(4) transformations on the four-component Dirac spinors. Now the operator $\mathcal{W}^i_1$ transforms, for example, $\ket{00000001}$ into $w_{11} \ket{00000001} + w_{21} \ket{00000100} + w_{31} \ket{00010000} + w_{41} \ket{01000000}$, mixing color 1 among the four spinors. As shown in Fig.~\ref{fig:Wsu2_2d}, this mixing is possible with Givens rotations~\cite{Kivlichan:2018bqq,Jiang:2017pyp}, and using an SU(4) Euler angle decomposition \cite{Tilma:2002kf}
\begin{equation}
    W_\pm^i = e^{\frac{i}{2} \lambda_2 \theta_6} e^{\frac{i}{2} \lambda_5 \theta_5} e^{\frac{i}{2} \lambda_3 \phi_7} e^{\frac{i}{2} \lambda_{10} \theta_4} e^{\frac{i}{2} \lambda_2 \theta_3} e^{\frac{i}{2} \lambda_5 \theta_2} e^{\frac{i}{2} \lambda_2 \theta_1}
\end{equation}
$\lambda_2,\lambda_5,\lambda_{10}$ are generalized $Y$ gates, and $\lambda_3$ is a generalized $Z$ gate. (Eight other $\phi_7$-like Euler angles are unnecessary for our $W_\pm^i$ matrices.) In qubit space, each $e^{\frac{i}{2} \lambda \theta}$ with $\lambda=\lambda_2,\lambda_5,\lambda_{10}$ becomes a fermionic Givens rotation between spinor mode 1 and spinor mode 2, 3, or 4 of the same color. Since $W_\pm^i$ acts on the fermion modes, the circuit must apply the full fermionic lift of $W_\pm^i$, $\mathcal{W}\psi^\dag_{\alpha,c}\mathcal{W}^\dag=\sum_\beta (W_\pm^i)_{\beta\alpha}\psi^\dag_{\beta,c}$, on every occupation state, including states where one color holds several fermions in different spinor components. A Givens rotation does this with a single control: a CX maps the pair of modes onto one qubit, a singly controlled $R^y$ rotates it, and a second CX maps it back (Fig.~\ref{fig:Wsu2_2d}). The controlled $Z^{\otimes k}$ gates account for the Jordan-Wigner phases of the $k$ qubits between non-adjacent modes. Finally, $\lambda_3$ gives the phase gates $P(\pm\phi_7/2)$ on modes 1 and 2. Applying $\mathcal{W}$ once per color gives the full spinor diagonalization of Fig.~\ref{fig:Wsu2_34d_full}.

\begin{figure}[htbp]
    \centering
    \includegraphics[width=\linewidth]{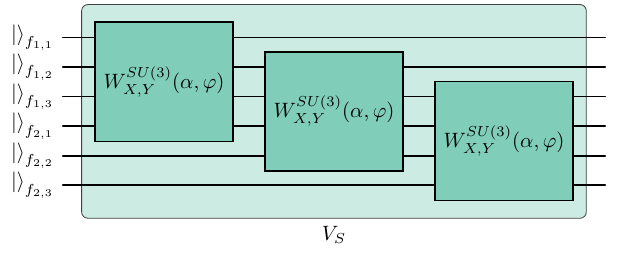}
    \includegraphics[width=0.72\linewidth]{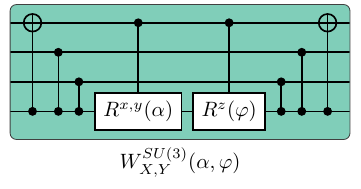}
	\caption{Spinor diagonalization for SU(3) Wilson fermions in $d=1,2$. The block at the bottom is repeated on different subsets of the qubits in the full circuit at the top.}
    \label{fig:wsu312d}
\end{figure}

We now turn to SU(3). The case for Wilson fermions in SU(3) works out similarly to SU(2), with the biggest change coming from the need for a slightly longer parity-check chain from the SU(3) color degree fermions. In $d=1,2$, on each site there are six fermions for different colors and spinor components. Their occupation number basis is $\{ 0,1 \}^{\otimes 6}$. Now, $\mathcal{W}_1^i$ mixes $\ket{ab0cd1}$ and $\ket{ab1cd0}$, $\mathcal{W}_2^i$ mixes $\ket{a0bc1d}$ and $\ket{a1bc0d}$, and $\mathcal{W}_3^i$ mixes $\ket{0ab1cd}$ and $\ket{1ab0cd}$, for $a,b,c,d=0,1$. We provide the quantum circuits for these diagonalizing operations in Fig. \ref{fig:wsu312d}.

\begin{figure}
    \centering
    \includegraphics[width=0.9\linewidth]{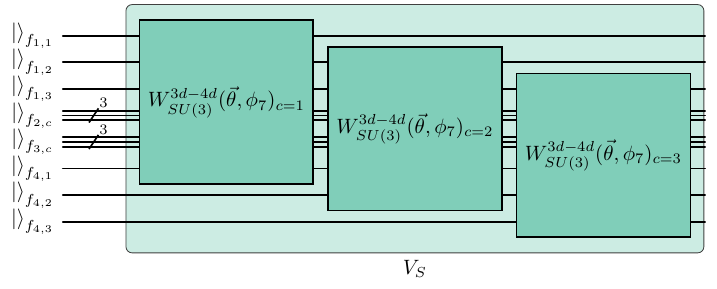}
    \caption{Full spinor diagonalization for SU(3) Wilson fermions in $d=3,4$, one circuit $W^{3d-4d}_{SU(3)}(\vec{\theta},\phi_7)$ of Fig.~\ref{fig:su3wilson34d} per color $c$. Bundles $f_{2,c}$ and $f_{3,c}$ hold the three colors of spinors 2 and 3.}
    \label{fig:wsu3_34d_full}
\end{figure}

\begin{figure*}
    \centering
    \includegraphics[width=\textwidth]{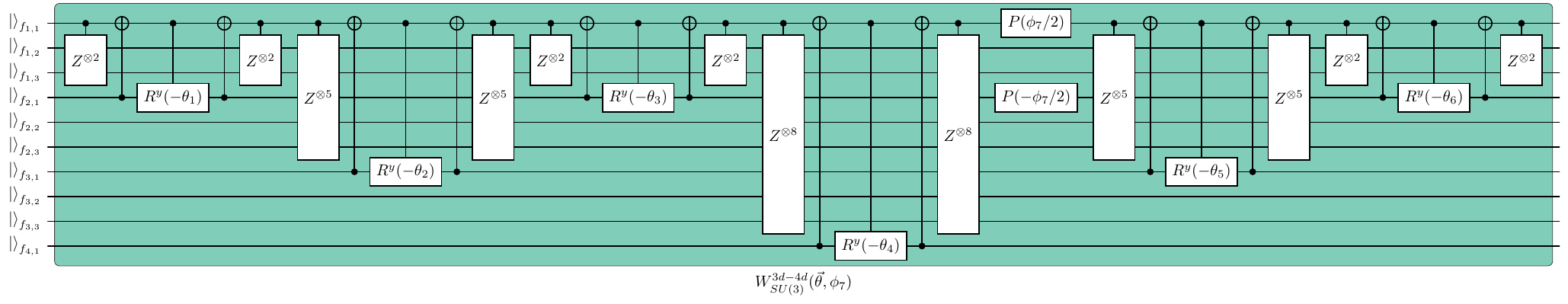}
    \caption{The circuit $W^{3d-4d}_{SU(3)}(\vec{\theta},\phi_7)$, with the angles of Tab.~\ref{tab:34spinor_angles}. Controlled $Z^{\otimes k}$ gates handle the fermionic anticommutation relations. The full spinor diagonalization is shown in Fig.~\ref{fig:wsu3_34d_full}.}
    \label{fig:su3wilson34d}
\end{figure*}

In $d=3,4$, there are twelve fermions on each site of different colors and spinor components, with a Hilbert space spanned by $\{ 0,1 \}^{\otimes 12}$. The same tools discussed above are used to build the quantum circuits shown in Figs.~\ref{fig:wsu3_34d_full} and~\ref{fig:su3wilson34d} for the spinor diagonalization.
The only change from SU(2) is that the Jordan-Wigner strings between non-adjacent modes are longer.

\subsection{Circuit Costs}

Given we now have a method for diagonalizing the rotations, it is important to discuss the fault-tolerant resource costs for each of the quantum circuit operators. 
These resources can be broken down using subcircuits that are provided in figures earlier in this section.

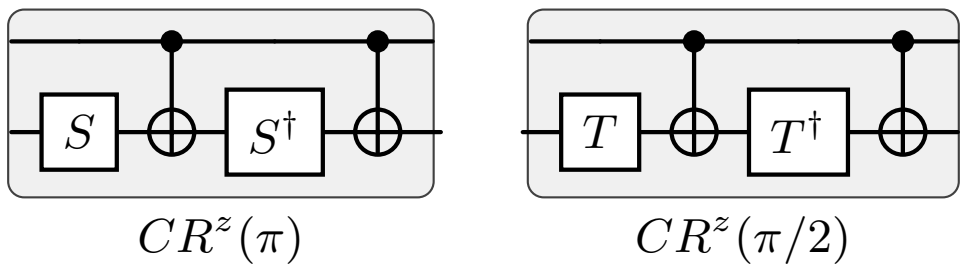
\begin{figure}[htbp]
\centering
\begin{tikzpicture}
\node[scale=1.0]{\begin{quantikz}[classical gap=0.08cm,row sep={0.6cm,between origins},column sep=0.2cm]
& \gategroup[2,steps=4,style={rounded corners=3pt,draw=black!75,line width=0.4pt,fill=black!6,inner xsep=3pt,inner ysep=1pt},background,label style={label position=below,anchor=north,yshift=-0.2cm}]{$CR^z(\pi)$} & \ctrl{1} & & \ctrl{1} & \midstick[2,brackets=none]{~~} & \gategroup[2,steps=4,style={rounded corners=3pt,draw=black!75,line width=0.4pt,fill=black!6,inner xsep=3pt,inner ysep=1pt},background,label style={label position=below,anchor=north,yshift=-0.2cm}]{$CR^z(\pi/2)$} & \ctrl{1} & & \ctrl{1} & \\
& \gate{S} & \targ{} & \gate{S^\dagger} & \targ{} & & \gate{T} & \targ{} & \gate{T^\dagger} & \targ{} &
\end{quantikz}
};
\end{tikzpicture}
\caption{Circuits for the controlled $R^z$ with angles $\pi$ and $\pi/2$.}
\label{fig:crzspecial}
\end{figure}

The single qubit controlled rotations with angles $\pi$ can be synthesized with 0 T gates, and the rotations with $\pi/2$ can be synthesized with 2 T gates. Circuits from \textsc{Qiskit} for both rotations are given in Fig. \ref{fig:crzspecial}.

\noindent Using this information we can identify the T gate costs for $1d$ and $2d$ simulations. Each $\mathcal{W}^i_\pm$ costs $2N$ T gates. The costs depend only on whether the finite subgroup is of SU(2) or SU(3), and not on the particular subgroup. Moreover, the rotations can be synthesized using a finite number of T gates.

In $3d$ and $4d$ each block element has at most 5 nontrivial rotations, all singly controlled. All Euler angles in Tab.~\ref{tab:34spinor_angles} are multiples of $\pi/2$: the two $R^y(\pi/2)$ rotations cost 2 T gates each, and the rotations with angle $\pi$ and the phase gates are Clifford. Each $\mathcal{W}^i_\pm$ therefore costs $4N$ T gates and no Toffoli gates.

At this point we can consider the general resource costs of the diagonalizing rotations. In all dimensions the controlled rotations are exact in Clifford+T (Fig.~\ref{fig:crzspecial}), so no approximate synthesis is needed. The spinor diagonalization of Wilson fermions then costs
\begin{equation}
    \mathfrak{C}^{d}_{\rm spinor}(\text{SU}(N)) = 8\lceil d/2\rceil N
    \label{eq:spinorcost}
\end{equation}
T gates.
A key feature to note is that the spinor diagonalizations are exact up to gate errors, at least for the cases of interest for experimentally realizable studies.

\section{Hopping Diagonalization}
\label{sec:hopping}

The final step of the diagonalizing procedure is to allow for mixing between the neighboring sites. This requires us to diagonalize a fermionic bilinear of the form
\begin{equation}
    \phi_\alpha \psi^\dag_{\alpha,c}(\vec{s}) \psi_{\alpha,c}(\vec{s}+a\vec{e}_i) \lambda_c(g) + \text{H.c.}
\end{equation}
where $\phi_\alpha$ is either $\varphi_{s,i}$ for staggered fermions or $[1-r\gamma^0]_{\alpha\alpha}$ for Wilson fermions, and $\lambda_c(g) = \tilde{D}_{cc}(g)$. For this, we need a squish operation that maps group elements to their corresponding eigenvalue class.

The finite groups and their corresponding possible eigenvalues are listed in Tab. \ref{tab:su2mapeigenvalues} for the SU(2) finite groups and Tab. \ref{tab:su3mapeigenvalues} for the SU(3) finite groups. The Euler angles in Sec.~\ref{sec:gauge} were chosen such that the eigenvalues have the eigenordering shown in these tables. 

\begin{table}[tbp]
\caption{Mapping of eigenorderings to ancilla registers for SU(2) finite subgroups.}
\label{tab:su2mapeigenvalues}
\centering
\begin{tabular}{ccc}
\hline\hline
Minimal Group & Ancilla State & Eigenordering \\
\hline
\multirow{3}{*}{$\mathbb{Q}_8$}
  & $\ket{000}$ & $\{1, 1\}$ \\
  & $\ket{001}$ & $\{-1, -1\}$ \\
  & $\ket{010}$ & $\{i, -i\}$ \\
\hline
\multirow{2}{*}{$\mathbb{BT}$}
  & $\ket{100}$ & $\left\{\frac{-1+i\sqrt{3}}{2}, \frac{-1-i\sqrt{3}}{2}\right\}$ \\
  & $\ket{110}$ & $\left\{\frac{1+i\sqrt{3}}{2}, \frac{1-i\sqrt{3}}{2}\right\}$ \\
\hline
\multirow{2}{*}{$\mathbb{BO}$}
  & $\ket{101}$ & $\left\{\frac{1+i}{\sqrt{2}}, \frac{1-i}{\sqrt{2}}\right\}$ \\
  & $\ket{111}$ & $\left\{\frac{-1+i}{\sqrt{2}}, \frac{-1-i}{\sqrt{2}}\right\}$ \\
\hline\hline
\end{tabular}
\end{table}

\begin{table}[tbp]
\caption{Mapping of eigenorderings to ancilla registers for SU(3) finite subgroups, where $\omega_3=e^{2\pi i /3}$ and $\omega_{18}=e^{i\pi/9}$.}
\label{tab:su3mapeigenvalues}
\centering
\begin{tabular}{ccc}
\hline\hline
Minimal Group & Ancilla State & Eigenordering \\
\hline
\multirow{4}{*}{$\Delta(27)$}
  & $\ket{00000}$ & $\{1,1,1\}$ \\
  & $\ket{00001}$ & $\{\omega_3,\omega_3,\omega_3\}$ \\
  & $\ket{00010}$ & $\{\omega_3^2,\omega_3^2,\omega_3^2\}$ \\
  & $\ket{00011}$ & $\{\omega_3^2,\omega_3,1\}$ \\
\hline
\multirow{3}{*}{$\Delta(54)$}
  & $\ket{00100}$ & $\{-1,-1,1\}$ \\
  & $\ket{00101}$ & $\{\omega_3,-\omega_3,-\omega_3\}$ \\
  & $\ket{00110}$ & $\{\omega_3^2,-\omega_3^{-1},-\omega_3^{-1}\}$ \\
\hline
\multirow{3}{*}{$\Sigma(36 \times 3)$}
  & $\ket{01000}$ & $\left\{e^{\frac{5i\pi}{6}},\omega_3^2,e^{-\frac{i\pi}{6}}\right\}$ \\
  & $\ket{10000}$ & $\left\{e^{-\frac{5i\pi}{6}},\omega_3,e^{\frac{i\pi}{6}}\right\}$ \\
  & $\ket{11000}$ & $\{-i,i,1\}$ \\
\hline
\multirow{12}{*}{$\Sigma(216 \times 3)$}
  & $\ket{01001}$ & $\{\omega_{18}^{4},\omega_{18}^{-2},\omega_{18}^{-2}\}$ \\
  & $\ket{01010}$ & $\{\omega_{18}^{-4},\omega_{18}^{2},\omega_{18}^{2}\}$ \\
  & $\ket{01101}$ & $\{\omega_{18}^{5},\omega_{18}^{-4},\omega_{18}^{-1}\}$ \\
  & $\ket{01110}$ & $\{\omega_{18}^{-5},\omega_{18}^{4},\omega_{18}\}$ \\
  & $\ket{10001}$ & $\{\omega_{18}^{7},\omega_{18}^{-5},\omega_{18}^{-2}\}$ \\
  & $\ket{10010}$ & $\{\omega_{18}^{-7},\omega_{18}^{5},\omega_{18}^{2}\}$ \\
  & $\ket{10101}$ & $\{\omega_{18}^{8},\omega_{18}^{-4},\omega_{18}^{-4}\}$ \\
  & $\ket{10110}$ & $\{\omega_{18}^{-8},\omega_{18}^{4},\omega_{18}^{4}\}$ \\
  & $\ket{11001}$ & $\{\omega_{18}^{8},\omega_{18}^{-7},\omega_{18}^{-1}\}$ \\
  & $\ket{11010}$ & $\{\omega_{18}^{-8},\omega_{18}^{7},\omega_{18}\}$ \\
  & $\ket{11101}$ & $\{\omega_{18}^{8},\omega_{18}^{8},\omega_{18}^{2}\}$ \\
  & $\ket{11110}$ & $\{\omega_{18}^{-8},\omega_{18}^{-8},\omega_{18}^{-2}\}$ \\
\hline\hline
\end{tabular}
\end{table}

Just as with the group element diagonalization, we need a specific mapping for the eigenorderings to an ancilla register, which is also given in our tables.
We again use binary polynomials to compress these mappings. We first define a polynomial to describe a specific eigenordering, which we denote as $\mathfrak{P}(\mathbb{G}; \lbrace \lambda_i\rbrace)$. Then, we use linear combinations of these flags to map the polynomials to their corresponding compressed register $|a_n\ldots a_1\rangle$.

\subsection{SU(2) Squish Operations}

We start by defining the polynomials that appear in the SU(2) finite subgroups we consider. The polynomials for $\mathbb{Q}_8$ are given by
\begin{align}
    \mathfrak{P}(\mathbb{Q}_8; \lbrace 1, 1\rbrace) = &\bar{x}_1\bar{x}_2\bar{x}_3\notag\\
    \mathfrak{P}(\mathbb{Q}_8; \lbrace -1, -1\rbrace) = &x_1\bar{x}_2\bar{x}_3\notag\\
    \mathfrak{P}(\mathbb{Q}_8; \lbrace i, -i\rbrace) = &x_2 \oplus x_3\bar{x}_2.
\end{align}
The polynomials for $\mathbb{BT}$ are given by
\begin{align}
    \mathfrak{P}(\mathbb{BT}; \lbrace 1, 1\rbrace) &= \bar{x}_5\bar{x}_4\bar{x}_3\bar{x}_2\bar{x}_1\notag\\
    \mathfrak{P}(\mathbb{BT}; \lbrace -1, -1\rbrace) &= \bar{x}_5\bar{x}_4\bar{x}_3\bar{x}_2x_1 \notag\\
    \mathfrak{P}(\mathbb{BT}; \lbrace i, -i\rbrace) &=\bar{x}_5\bar{x}_4(x_2 \oplus x_3\bar{x}_2) \notag\\
    \mathfrak{P}(\mathbb{BT}; \lbrace \frac{1\pm i\sqrt{3}}{2}\rbrace) &= x_5x_1\oplus x_4 (\bar{x}_1\oplus \bar{x}_3\bar{x}_2)\notag\\
    \mathfrak{P}(\mathbb{BT}; \lbrace \frac{-1\pm i\sqrt{3}}{2}\rbrace) &= x_5\bar{x}_1\oplus x_4 (x_1\oplus \bar{x}_3\bar{x}_2).
\end{align}
Finally, the polynomials for $\mathbb{BO}$ are given by
\begin{align}
    \mathfrak{P}(\mathbb{BO}; \{1, 1\}) &= \bar{x}_6 \mathfrak{P}(\mathbb{BT}; \lbrace 1, 1\rbrace)\notag\\
    \mathfrak{P}(\mathbb{BO}; \{-1, -1\}) &= \bar{x}_6 \mathfrak{P}(\mathbb{BT}; \{-1, -1\})\notag\\
    \mathfrak{P}(\mathbb{BO}; \{i, -i\}) &=\bar{x}_6\mathfrak{P}(\mathbb{BT};\{i,-i\})\oplus \notag\\
    &x_6(x_5x_3\oplus x_4 \bar{x}_2\oplus\bar{x}_5\bar{x}_4(\bar{x}_3\oplus \bar{x}_2) )\notag\\
    \mathfrak{P}(\mathbb{BO}; \{\frac{1\pm i \sqrt{3}}{2}\}) &= \bar{x}_6\mathfrak{P}(\mathbb{BT}; \lbrace \frac{1\pm i\sqrt{3}}{2}\rbrace)\notag\\
    \mathfrak{P}(\mathbb{BO}; \{\frac{-1\pm i \sqrt{3}}{2}\}) &= \bar{x}_6 \mathfrak{P}(\mathbb{BT}; \lbrace \frac{-1\pm i\sqrt{3}}{2}\rbrace)\notag\\
    \mathfrak{P}(\mathbb{BO}; \{\frac{1\pm i}{\sqrt{2}}\}) &= x_6(x_5\bar{x}_3x_1\oplus x_4x_2\bar{x}_1\oplus \notag\\
    &\bar{x}_5\bar{x}_4(\bar{x}_3\bar{x}_2\bar{x}_1 \oplus x_3x_2x_1))\notag\\
    \mathfrak{P}(\mathbb{BO}; \{\frac{-1\pm i }{\sqrt{2}}\}) &= x_6(x_5\bar{x}_3\bar{x}_1\oplus x_4x_2x_1 \oplus\notag\\
    &\bar{x}_5\bar{x}_4(x_3x_2\bar{x}_1\oplus\bar{x}_3\bar{x}_2x_1))
\end{align}

\begin{figure*}[t]
    \centering
    \includegraphics[width=\textwidth]{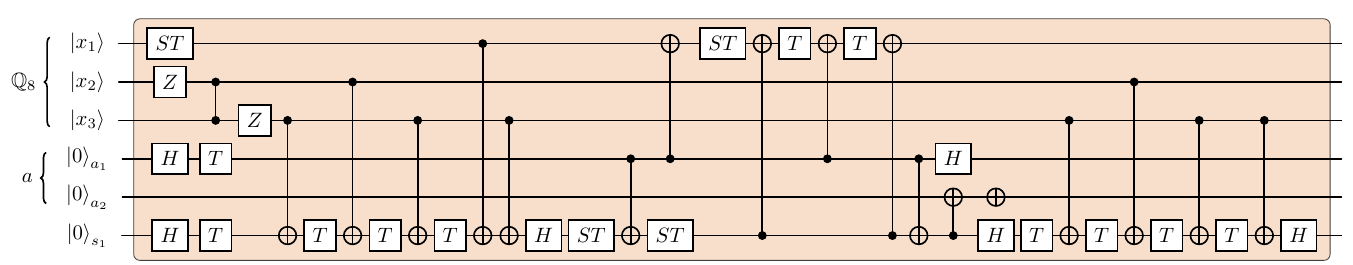}
    \caption{$\mathfrak{U}_{\rm Eig.\ Squish}$ for $\mathbb{Q}_8$, the circuit costed in Tab.~\ref{tab:su2hopsquishcosts}, after the ZX reduction of App.~\ref{sec:logic-simplification}. $ST$ is the product of the S and T gates.}
    \label{fig:q8bthopsquish}
\end{figure*}

We need at most a 3-qubit ancilla register for the eigenvalue computations. We provide a mapping for the eigenvalue pairs to the ancilla register in Tab. \ref{tab:su2mapeigenvalues}. We denote this ancilla register with the state $|a_3 a_2 a_1\rangle$. For $\mathbb{Q}_8$ the binary polynomial mapping is
\begin{align}
    a_1 =& x_1 \bar{x}_2 \bar{x}_3\notag\\
    a_2 =& x_3 \oplus x_2 \bar{x}_3.
\end{align}
One can see that this mapping makes sense as $a_1$ is flagged if and only if $x_2$ and $x_3$ are both 0 and $x_1=1$ which corresponds to $g=-1$. Meanwhile $a_2$ is flagged if $x_2$ or $x_3$ are 1 regardless of the flag on $x_1$. The quantum circuit for this set of operators is in Fig. \ref{fig:q8bthopsquish}.

We can extend this further to the finite group $\mathbb{BT}$. In this case we use the same mapping as in Tab.~\ref{tab:su2mapeigenvalues}, but now we have the following assignment for $a_1$, $a_2$, and $a_3$
\begin{align}
    a_1 = & x_1 \bar{x}_2 \bar{x}_3 \bar{x}_4 \bar{x}_5 \notag\\
    a_2 = & \bar{x}_5\bar{x}_4(x_2 \oplus x_3 \bar{x}_2) \oplus x_5x_1\oplus x_4(\bar{x}_1\oplus \bar{x}_3\bar{x}_2)\notag\\
    a_3 = & x_4 \oplus x_5.
\end{align}
This circuit is too large to show here, and it is available in the repository associated with this paper~\cite{Hidalgo:repo}.

Finally the polynomial mapping for $\mathbb{BO}$ is given by the following:
\begin{align}
    a_1 = & \bar{x}_6a_1^{\mathbb{BT}}\oplus x_6\big(\bar{x}_5\bar{x}_4(\bar{x}_3\oplus x_2)\oplus x_5\bar{x}_3\oplus x_4x_2\big)\notag\\
    a_2 = & \bar{x}_6a_2^{\mathbb{BT}}\oplus x_6\big(\bar{x}_5\bar{x}_4(1\oplus \bar{x}_3\bar{x}_2\bar{x}_1\oplus x_3x_2x_1)\notag\\
    &\oplus x_5(1\oplus \bar{x}_3x_1)\oplus x_4(1\oplus x_2\bar{x}_1)\big)\notag\\
    a_3 = & \bar{x}_6a_3^{\mathbb{BT}}\oplus x_6\big(\bar{x}_5\bar{x}_4(\bar{x}_3\oplus x_2)\oplus x_5\bar{x}_3\oplus x_4x_2\big),
\end{align}
where $a_i^{\mathbb{BT}}$ are the $\mathbb{BT}$ polynomials above. This circuit is also available in the repository~\cite{Hidalgo:repo}.

With a circuit for the squish operations in hand, we now enumerate the resource costs. Each of the squish circuits can be represented exactly using a finite number of T gates. The T counts of the optimized circuits (App.~\ref{sec:logic-simplification}) are given in Tab.~\ref{tab:su2hopsquishcosts}. 

\begin{table}[H]
\caption{Resource costs of $\mathfrak{U}_{\rm Eig.\ Squish}$ (Fig.~\ref{fig:hoppingfinal}) for the SU(2) and SU(3) finite groups.}
\label{tab:su2hopsquishcosts}
\label{tab:su3hopsquishcosts}
\centering
    \begin{tabular}{ccc}
    \hline\hline 
    Group & T gates & $n_s$\\
    \hline
    $\mathbb{Q}_8$ & 15 & 1\\
    $\mathbb{BT}$ & 35 & 3\\
    $\mathbb{BO}$ & 66 & 5\\\hline
    $\Delta(27)$ & 20 & 1\\
    $\Delta(54)$ & 106 & 11\\
    $\Sigma(36\times3)$ & 214 & 23\\
    $\Sigma(72\times3)$ & 343 & 51\\
    $\Sigma(216\times3)$ & 2252 & 150\\\hline\hline 
    \end{tabular}
\end{table}

\subsection{SU(3) Squish Operations}

Similar to the squish operations for the SU(3) Euler angles, the circuits are too large to write out here, but they are available in the repository associated with this paper~\cite{Hidalgo:repo}. The various eigenvalues and the associated bitstrings are provided in Tab. \ref{tab:su3mapeigenvalues}. The T counts of the optimized circuits (App.~\ref{sec:logic-simplification}) are given in Tab.~\ref{tab:su3hopsquishcosts}.

However, just like in the color diagonalization case, we also need to compute the ``parity'' of the states onto a scratch register for the eigenvalue diagonalizations. 
The required Toffoli cost for this is provided in Table \ref{tab:su3flaghop}.

\begin{table}[H]
\caption{Bitstring compute costs for SU(3) eigenvalues.}
\label{tab:su3flaghop}
\centering
    \begin{tabular}{ccc}
    \hline\hline
    Group &  Toffoli Gates & T gates \\\hline
$\Delta(27)$ & 8 & 56\\
$\Delta(54)$ & 28& 196\\
$\Sigma(36\times3)$ & 100& 700\\
$\Sigma(72\times3)$ & 100& 700\\
$\Sigma(216\times3)$& 220&1540\\\hline\hline 
    \end{tabular}
\end{table}

\subsection{Hopping Diagonalization}

\begin{figure}[H]
    \includegraphics[width=\linewidth]{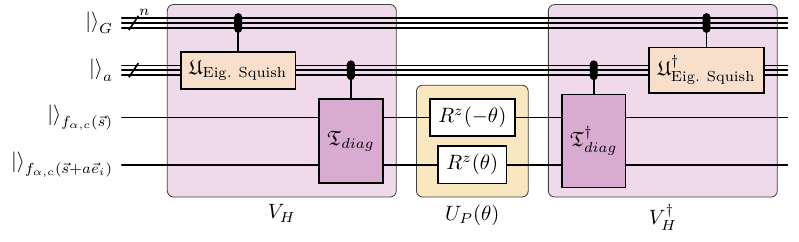}
    \caption{The hopping diagonalization $V_H$, phasing $U_P(\theta)$ and $V_H^\dagger$, applied after $V_C$ and $V_S$.}
    \label{fig:hoppingfinal}
\end{figure}

\begin{figure}[H]
    \centering
    \includegraphics{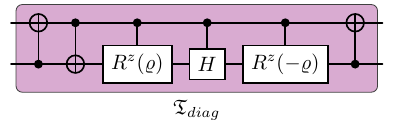}
    \caption{Subcircuit $\mathfrak{T}_{diag}$ of Fig.~\ref{fig:hoppingfinal}.}
    \label{fig:hoppingdiagonalizer}
\end{figure}

Now that we have computed the eigenvalue classes, we use a fermionic swap network~\cite{Kivlichan:2018bqq} to get the fermions with the same diagonalized spin and color indices next to each other without needing to introduce any long chain of $Z$ matrices. We are then left with the following type of operator to apply on the quantum computer
\begin{equation}
    e^{-i\theta (\phi_\alpha \sigma^+_{\alpha,c}(\vec{s}) \sigma^-_{\alpha,c}(\vec{s}+a\vec{e}_i) \lambda_c(g) + \text{H.c.})}
\end{equation}
where $\theta$ is an additional real-valued simulation parameter such as $\Delta t$. We can simplify the diagonalization process by fixing $\alpha,c,g$ and realizing that this requires slightly different diagonalizations for the values of $\alpha,c,g$ but otherwise is a tensor product across a collection of two qubit Hilbert spaces. This resolves to diagonalizing the two-qubit Hamiltonian
\begin{equation}
    \frac{\delta (X_1 X_2 + Y_1 Y_2) + \gamma (Y_1 X_2 - X_1 Y_2)}{2}
\end{equation}
where $\delta$ and $\gamma$ are the real and imaginary components of $\phi_\alpha \lambda_c(g)$. We can now write down a quantum circuit for this transformation as provided in Fig. \ref{fig:hoppingdiagonalizer}. The angle $\varrho$ for the circuit is given by $\varrho = i\log(\phi_\alpha \lambda_c(g))$.
The controlled Hadamard gate can be built with only two T gates using \textsc{Qiskit}~\cite{Javadi-Abhari:2024kbf}. So this procedure costs  
\begin{align}
    \mathfrak{C}_{V_H} = 38.8+4.6 \log_2(1 / \varepsilon)
\end{align}
Meanwhile the full hopping rotation for a given spinor-color index site-pair can be written as shown in Fig.~\ref{fig:hoppingfinal}.

The total T costs $\mathfrak{C}_{\rm hop}(\mathbb{G})$ of the hopping diagonalization and evolution are listed for all the finite groups of interest in the last column of Tab.~\ref{tab:fermion_costs}, per spin register for the SU(3) groups. The table also collects the color diagonalization costs of Sec.~\ref{sec:gauge}. The spinor diagonalization cost of Sec.~\ref{sec:spin} is the same for all subgroups of SU($N$), Eq.~\eqref{eq:spinorcost}. Both enter the link costs of Sec.~\ref{sec:resources}.

\begin{table}
\caption{Resource costs for individual diagonalization components of the fermion hopping terms. The color diagonalization costs $\mathfrak{C}_{\mathcal{G}}(\mathbb{G})$ use the base-angle codes of Sec.~\ref{sec:baseangles}. The spinor diagonalization cost is the same for all subgroups of SU($N$) and is given by Eq.~\eqref{eq:spinorcost}.}
\label{tab:fermion_costs}
    \setlength{\tabcolsep}{1.6pt}
    \begin{tabular}{c|cc}
    \hline\hline$\mathbb{G}$ & $\mathfrak{C}_{\mathcal{G}}(\mathbb{G})$& $\mathfrak{C}_{\rm hop}(\mathbb{G})$\\\hline
        $\mathbb{Q}_8$ & 173.2+18.4$\log_2(1/\varepsilon)$&$262.8{+}27.6\log_2(1/\varepsilon)$\\
        $\mathbb{BT}$ & 306.8+27.6$\log_2(1/\varepsilon)$&$458{+}46\log_2(1/\varepsilon)$\\
        $\mathbb{BO}$ & 538.6+32.2$\log_2(1/\varepsilon)$&$1218.4{+}128.8\log_2(1/\varepsilon)$\\\hline
        $\Delta(27)$ & 782.2+41.4$\log_2(1/\varepsilon)$&$1083.2{+}110.4\log_2(1/\varepsilon)$\\
        $\Delta(54)$ & 1664.4+59.8$\log_2(1/\varepsilon)$&$2233.6{+}193.2\log_2(1/\varepsilon)$\\
        $\Sigma(36\times3)$& 4654.4+82.8$\log_2(1/\varepsilon)$&$4156{+}276\log_2(1/\varepsilon)$\\
        $\Sigma(72\times3)$& 7238.4+82.8$\log_2(1/\varepsilon)$&$4414{+}276\log_2(1/\varepsilon)$\\
        $\Sigma(216\times3)$& 22919.2+144.9$\log_2(1/\varepsilon)$&$12705.6{+}607.2\log_2(1/\varepsilon)$\\\hline\hline 
    \end{tabular}
\end{table}

\section{Mass Operator}
\label{sec:mass}

The mass term is straightforward to apply for both the staggered and Wilson type fermions. For staggered fermions, it is a rotation of the form
\begin{equation}
    e^{-i\theta (-1)^{s} m \psi^\dagger(\vec{s}) \psi(\vec{s})} \propto e^{i \theta (-1)^{s} m Z / 2}
\end{equation}
where we used $\psi^\dagger\psi=(1-Z)/2$ and dropped a global phase. This is a synthesized $R^z$ rotation, of which we need $|\Lambda| N_\text{flavor}N_\text{color}$ per Trotter step. This is a subleading correction, even compared to the pure gauge costs.

For Wilson fermions the problem is slightly more complicated and needs to account for the specific choice of gamma matrix basis and the dimensionality of the theory. For our encoding choice, this ends up being $2\lceil d/2\rceil |\Lambda| N_\text{flavor}N_\text{color}$ $R^z$ rotations. We denote the product of these rotations by $\mathfrak{U}_{\rm mass}$.

\section{Resource Estimations}
\label{sec:resources}

We highlight now the full resource costs for simulations of SU(2) and SU(3) LGTs using arbitrary numbers of fermions in either a staggered or Wilson encoding. We posit that these results are complementary to the existing resource estimates in ~\cite{Gustafson:2022xdt,Gustafson:2023kvd,Lamm:2024jnl,Gustafson:2024kym,Murairi:2024xpc} and to the fault-tolerant estimates for 1+1D theories with fermions of Refs.~\cite{Shaw:2020udc,Davoudi:2022xmb}. We also contend that these results should be compared to the full Kogut-Susskind Hamiltonian estimates of Refs. \cite{Kan:2021xfc} and \cite{Rhodes:2024zbr} (see also Refs.~\cite{Davoudi:2026pcu,Rhodes:2026atz}) as they are the current full $2d$ and $3d$ estimates for fiducial calculations of LGTs with matter, and the only calculations where meaningful quantum advantage in particle physics is feasible.

The full lattice costs of $\mathfrak{U}_{\rm mass}$ are
\begin{align}\label{eq:masscost}
    \mathfrak{C}^{S}_{\rm mass} = &N_\psi(9.2 + 1.15 \log_2(1/\varepsilon))\\
    \mathfrak{C}^{W}_{\rm mass} = &2\lceil d/2\rceil N_\psi(9.2 + 1.15 \log_2(1/\varepsilon))
\end{align}
where $N_\psi=|\Lambda| N_\text{flavor} N_\text{color}$ is the number of fermionic modes per spinor component, and the superscripts $S$ and $W$ denote staggered and Wilson fermions. Meanwhile the costs for a single link in the hopping term are
\begin{align}
    \mathfrak{C}^{S}(\mathbb{G}) =& 2 \mathfrak{C}_{\mathcal{G}}(\mathbb{G}) + \mathfrak{C}_{\rm hop}(\mathbb{G})\label{eq:linkS}\\ \mathfrak{C}^{W}(\mathbb{G}) =& 2\lceil d / 2\rceil \left[2 \mathfrak{C}_{\mathcal{G}}(\mathbb{G}) + \mathfrak{C}_{\rm hop}(\mathbb{G})\right] + \mathfrak{C}^{d}_{\rm spinor}(\mathbb{G})\label{eq:linkW}
\end{align}
where $N$ is the dimension of the fiducial representation of $\mathbb{G}$. After spinor diagonalization the Wilson hopping term is diagonal in the spinor index, so it splits into $2\lceil d/2\rceil$ (the number of spinor components) staggered-like hopping terms. $\mathfrak{C}^{d}_{\rm spinor}$ counts rotating both sites of the link ($\mathcal{W}^i_+$ on $\vec{s}$, $\mathcal{W}^i_-$ on $\vec{s}+a\vec{e}_i$) and undoing them, i.e.\ four $\mathcal{W}$ applications of $2\lceil d/2\rceil N$ T gates each, giving $\mathfrak{C}^{d}_{\rm spinor}=8\lceil d/2\rceil N$.

We list the resource costs of the individual components involving gauge fields in Tab. \ref{tab:fermion_costs}.
The mass terms of Eq.~\eqref{eq:masscost} are a subleading cost of the total simulation, because they are local and independent of the gauge field discretization.

For staggered fermions, Eq.~\eqref{eq:linkS} gives the total cost of the hopping term on a single link (spinor register) for the SU(2) groups,
\begin{align}
    \mathfrak{C}^{S}(\mathbb{Q}_8) = & 609.2 + 64.4\log_2(1/\varepsilon)\notag\\
    \mathfrak{C}^{S}(\mathbb{BT}) = & 1071.6 + 101.2\log_2(1/\varepsilon)\notag\\
    \mathfrak{C}^{S}(\mathbb{BO}) = & 2295.6 + 193.2\log_2(1/\varepsilon)
\end{align}
and for the SU(3) groups,
\begin{align}
    \mathfrak{C}^{S}(\Delta(27)) = & 2647.6 + 193.2\log_2(1/\varepsilon)\notag\\
    \mathfrak{C}^{S}(\Delta(54)) = & 5562.4 + 312.8\log_2(1/\varepsilon)\notag\\
    \mathfrak{C}^{S}(\Sigma(36\times3)) = & 13464.8 + 441.6\log_2(1/\varepsilon)\notag\\
    \mathfrak{C}^{S}(\Sigma(72\times3)) = &18890.8 + 441.6\log_2(1/\varepsilon)\notag\\
    \mathfrak{C}^{S}(\Sigma(216\times3)) = & 58544 + 897\log_2(1/\varepsilon)
\end{align}

For Wilson fermions and SU$(N)$, $\mathfrak{C}^{d}_{\rm spinor}=8N\lceil d/2\rceil$, so that Eq.~\eqref{eq:linkW} reduces to
\begin{align}
    \mathfrak{C}^{W}(\mathbb{G}) = 2\lceil d/2\rceil\left[\mathfrak{C}^{S}(\mathbb{G})+4N\right]
\end{align}

\begin{table*}
\caption{Costs for various primitive gates calculated in~\cite{Gustafson:2022xdt,Gustafson:2023kvd,Gustafson:2024kym,Murairi:2024xpc,Perez:2025cxl,Gustafson:2026s216} or inferable therein as well as this paper. $^a$Truncations of the recursive $\Sigma(216\times3)$ fast Fourier transform to its subgroups, from Ref.~\cite{Gustafson:2026s216}.}
\label{tab:finitegrouppuregaugegatecosts}
    \begin{tabular}{cccccc}
   \hline\hline Group & $\mathfrak{U}_\times$ & $\mathfrak{U}_{-1}$ & $\mathfrak{U}_{Tr}(\theta)$ & $\mathfrak{U}_{FT}$ & $\mathfrak{U}_\Phi$ \\\hline
   $\mathbb{Q}_8$ & 7 & 7 & 73.6+9.2$\log_2(1/\varepsilon)$ & 14 & 73.6+9.2$\log_2(1/\varepsilon)$ \\
   $\mathbb{BT}$ & 154 & 28 & 101.2 + 12.65$\log_2(1/\varepsilon)$& 98 + 48.3$\log_2(1/\varepsilon)$&294.4+36.8$\log_2(1/\varepsilon)$\\
   $\mathbb{BO}$ & 392 & 112 & 350+4.6$\log_2(1/\varepsilon)$& 216+48.3$\log_2(1/\varepsilon)$&588.8+73.6$\log_2(1/\varepsilon)$\\
   \hline
   $\Delta(27)$ & 186 & 76 & 148.8 + 4.45$\log_2(1/\varepsilon)$ & 358.6+43.7$\log_2(1/\varepsilon)^a$& $2^6(9.2+1.15\log_2(1/\varepsilon))$  \\
   $\Delta(54)$ &196 & 90 & 1177.6+147.2$\log_2(1/\varepsilon)$ & 587+46$\log_2(1/\varepsilon)^a$& $2^7(9.2+1.15\log_2(1/\varepsilon))$  \\
   $\Sigma(36\times3)$ & 308 & 119 & 378+8.05$\log_2(1/\varepsilon)$ & 1110.6+55.2$\log_2(1/\varepsilon)^a$& $2^8(9.2 + 1.15\log_2(1/\varepsilon))$ \\
   $\Sigma(72\times3)$ & 1120 & 637 & 1414+8.05$\log_2(1/\varepsilon)$ & 5416.4+71.3$\log_2(1/\varepsilon)^a$ & $2^9(9.2 + 1.15\log_2(1/\varepsilon))$\\
   $\Sigma(216\times3)$& 2548 & 2065 & 30924+17.25$\log_2(1/\varepsilon)$ & 13597.2+489.9$\log_2(1/\varepsilon)$ & 330+11.5$\log_2(1/\varepsilon)$\\\hline\hline 
    \end{tabular}
\end{table*}

With these costs, we can now estimate the fiducial resource costs for a variety of finite groups. We summarize previously available results in Tab. \ref{tab:finitegrouppuregaugegatecosts}. The gates that are provided in the above table correspond to the primitives necessary for a pure gauge theory, $\mathfrak{U}_{-1}$ (inversion), $\mathfrak{U}_{\times}$ (multiplication), $\mathfrak{U}_{Tr}$ (trace-phasing), $\mathfrak{U}_{FT}$ (Fourier transform), and $\mathfrak{U}_{\Phi}$ (kinetic-term phasing). 
The total costs for the Kogut-Susskind Hamiltonian are
\begin{widetext}
\begin{align}
    \mathfrak{C}^F(H_{KS}; \mathbb{G}) = d N_t N_s^d \Big[2 \mathfrak{C}_{FT}(\mathbb{G}) + \mathfrak{C}_{\Phi}(\mathbb{G}) + (d-1)\Big(\frac{\mathfrak{C}_{Tr}(\mathbb{G})}{2} + 3\mathfrak{C}_{\times}(\mathbb{G}) + 3\mathfrak{C}_{-1}(\mathbb{G})\Big) + N_f\,\mathfrak{C}^{F}(\mathbb{G})\Big] + N_t\,\mathfrak{C}^F_{\rm mass},
\end{align}
\end{widetext}
where the superscript $F=\lbrace S, W\rbrace$ indicates staggered or Wilson fermions, respectively, and $\mathfrak{C}^F_{\rm mass}$ of Eq.~\eqref{eq:masscost} is the mass term on the whole lattice.\footnote{The $(d-1)$ coefficient of $\mathfrak{C}_{\times}(\mathbb{G})$ is 3, not the 6 listed in Table~I of Ref.~\cite{Carena:2022kpg}. Each plaquette circuit uses six $\mathfrak{U}_\times$ and six $\mathfrak{U}_{-1}$, and there are $(d-1)/2$ plaquettes per link, giving $3(d-1)$ of each. The factor of 2 in that table comes from counting each multiplication once on each of the two link registers it acts on.} Using this analysis we can enumerate the scaling of the number of T gates for a variety of interesting finite groups that approximate to varying degrees SU(2) and SU(3).

Using these results we can estimate the approximate resource costs and required synthesis error $\varepsilon_T$. Every cost in this section has the form $A+B\log_2(1/\varepsilon)$, and each $R^z$ gate contributes $1.15\log_2(1/\varepsilon)$ of it. Therefore, a simulation requires $N_R=B_{\rm tot}/1.15$ rotations, where $B_{\rm tot}$ is the coefficient of $\log_2(1/\varepsilon)$ in the total cost. We split the total synthesis error evenly over these rotations, so that each one is synthesized to $\varepsilon=\varepsilon_T/N_R$. Since $N_R$ does not depend on $\varepsilon$, this fixes $\varepsilon$ without iteration. In each Trotter step~\cite{trotter1959product} there are $dN_s^d$ links, each with the gauge cost of the bracket above and $N_f$ copies of the fermion link cost of Tab.~\ref{tab:fermion_costs}, and $N_s^d$ sites with the mass term.

For a fiducial simulation, we take $d=3$, $N_s=10$, $N_t=50$, $N_f=1$, and $\varepsilon_T=10^{-8}$. The resulting costs are given in Tab.~\ref{tab:fiducial}. Between $10^7$ and $10^9$ rotations are required, so each must be synthesized to $\log_2(1/\varepsilon)\approx 50$--$56$. The total costs range from $7.6\times10^{8}$ T gates for $\mathbb{Q}_8$ with staggered fermions to $8.7\times10^{10}$ for $\Sigma(216\times3)$ with Wilson fermions. Wilson fermions cost a factor of $2.2$--$3.4$ more than staggered fermions. Note that the fermions are not a small correction to the pure gauge simulation. For staggered fermions, the pure gauge terms are only $23$--$61\%$ of the total, and for Wilson fermions they are $7$--$28\%$.

For comparison, on the same $10^3$ lattice with $\varepsilon=10^{-8}$, $T\approx1$, $a=0.1$, an irrep truncation $\Lambda=10$, and $m,g\in\{0.1,1,10\}$, the second-order Trotterization of Kan and Nam~\cite{Kan:2021xfc} requires up to $3.0\times10^{49}$ T gates. Davoudi and Stryker~\cite{Davoudi:2026pcu} reduce the number of terms in this Trotterization; inserting their term counts into the cost formulas of Kan and Nam gives roughly $5\times10^{35}$ T gates. The qubitization of Rhodes \textit{et al.}~\cite{Rhodes:2024zbr} requires $10^{14}$--$10^{16}$ T gates.\footnote{From the formulas of Rhodes \textit{et al.}, with the SU(3) coefficient $12\,672N^d$ of their Eq.~(88) in place of the $384N^d$ of their Eq.~(95); this reproduces their Tab.~III to within $10\%$.} If our $N_t=50$ steps cover $T\approx1$, our costs are $10^{3}$--$10^{6}$ times smaller, although the comparison is not like-for-like: the error budgets of Kan and Nam and of Rhodes \textit{et al.} include the algorithmic error while ours includes only the synthesis error, and the gauge fields are truncated differently.

\begin{table*}
\caption{Fiducial T-gate costs of the Kogut-Susskind Hamiltonian with $N_f=1$ flavor of staggered or Wilson fermions in $d=3$ on a $10^3$ lattice with $N_t=50$ Trotter steps and total synthesis error $\varepsilon_T=10^{-8}$, split evenly over the $N_R$ rotations, so that each rotation is synthesized to $\varepsilon=\varepsilon_T/N_R$. ``Per link'' is the cost of one link (gauge and fermion) per Trotter step.}
\label{tab:fiducial}
\begin{tabular}{c|cccc|cccc}
\hline\hline
 & \multicolumn{4}{c|}{Staggered} & \multicolumn{4}{c}{Wilson}\\
$\mathbb{G}$ & $N_R$ & $\log_2(1/\varepsilon)$ & Per link & Total & $N_R$ & $\log_2(1/\varepsilon)$ & Per link & Total\\\hline
$\mathbb{Q}_8$ & $1.1\times10^{7}$ & 50.0 & $5.0\times10^{3}$ & $7.6\times10^{8}$ & $3.6\times10^{7}$ & 51.7 & $1.7\times10^{4}$ & $2.6\times10^{9}$\\
$\mathbb{BT}$ & $3.2\times10^{7}$ & 51.5 & $1.5\times10^{4}$ & $2.3\times10^{9}$ & $7.2\times10^{7}$ & 52.7 & $3.5\times10^{4}$ & $5.3\times10^{9}$\\
$\mathbb{BO}$ & $4.8\times10^{7}$ & 52.1 & $2.6\times10^{4}$ & $3.9\times10^{9}$ & $1.2\times10^{8}$ & 53.5 & $6.4\times10^{4}$ & $9.7\times10^{9}$\\\hline
$\Delta(27)$ & $4.7\times10^{7}$ & 52.1 & $2.4\times10^{4}$ & $3.7\times10^{9}$ & $1.2\times10^{8}$ & 53.4 & $6.4\times10^{4}$ & $9.6\times10^{9}$\\
$\Delta(54)$ & $9.1\times10^{7}$ & 53.0 & $4.8\times10^{4}$ & $7.2\times10^{9}$ & $2.1\times10^{8}$ & 54.2 & $1.2\times10^{5}$ & $1.8\times10^{10}$\\
$\Sigma(36\times3)$ & $1.1\times10^{8}$ & 53.3 & $6.7\times10^{4}$ & $1.0\times10^{10}$ & $2.8\times10^{8}$ & 54.7 & $1.8\times10^{5}$ & $2.7\times10^{10}$\\
$\Sigma(72\times3)$ & $1.5\times10^{8}$ & 53.8 & $1.1\times10^{5}$ & $1.6\times10^{10}$ & $3.3\times10^{8}$ & 54.9 & $2.4\times10^{5}$ & $3.6\times10^{10}$\\
$\Sigma(216\times3)$ & $2.5\times10^{8}$ & 54.5 & $2.5\times10^{5}$ & $3.7\times10^{10}$ & $6.0\times10^{8}$ & 55.7 & $5.8\times10^{5}$ & $8.7\times10^{10}$\\
\hline\hline
\end{tabular}
\end{table*}

\section{Conclusion and Outlook}
\label{sec:conclusions}

In this work, we have constructed a missing building block of the middleware stack for simulating LGTs, explicit circuits for fermionic hopping terms coupled to gauge bosons. We find that the fermionic primitives comprise some of the most expensive portions of the quantum simulation due to the $\mathcal{O}(N_f d N_s^d \log_2(|\mathbb{G}|))$ terms in the Hamiltonian, compared to the smaller number of terms from the gauge field circuits. This agrees with what was seen before in classical LGT simulations, where pure gluonic fields require fewer resources than simulations with dynamical fermions~\cite{DeGrand:2006zz,Gattringer:2010zz,Ukawa:2015eka}.  

Nevertheless, since our circuits are built from modules, the costs we report can be put together into resource estimates for many other field theories, and for approximations of full \QCD{} and SU(2) gauge theories. These can serve as stepping stones as the community moves on toward challenge problems such as transport coefficients and jet physics~\cite{Cohen:2021imf,Turro:2024pxu,Turro:2025sec,Barata:2022wim}, ab initio spectroscopy of resonances and atomic nuclei~\cite{Yamamoto:2022jnn,Ciavarella:2020vqm}, and various computationally difficult scattering processes.

While this work resolves an open question for finite subgroup simulations of lattice \QCD{} (\LQCD{}), several open questions remain for future simulations building upon this work. Chief among these, neither the gauge nor the fermion primitive gates for $\mathbb{BI}$ and $\Sigma(360\times3)$ are known in this formulation, since both lack the ordered product form that our constructions require.

Storing each angle as a sum of a few base angles (Sec.~\ref{sec:baseangles}) already reduces the color diagonalization cost by a factor of $1.3$--$2.7$ compared to one rotation per angle value. The color diagonalization costs reported here could also be reduced further. For some $g\in\mathbb{G}$, such as the diagonal elements, the diagonalization does not depend on a given angle, and we already leave the code of that angle free in the squish optimization (App.~\ref{sec:relabel}). Several angle values occur only on such elements. For example, 4 of the 10 values of $\phi_2$ in $\Delta(27)$ appear only on its diagonal elements. The rotations and flag computations for these values could then be removed.

For Wilson fermions, the color squish and flag computations are currently repeated for each of the $2\lceil d/2\rceil$ spinor components. The angle registers depend only on the group element, not on the spinor index, and they are kept live during the evolution. These computations could therefore be done once per link and shared by all spinor components, so that only the controlled rotations and the hopping diagonalization would need to be repeated. This holds for any finite subgroup of SU$(N)$, since the color diagonalization $V_C$ acts only on the color index and commutes with the spinor diagonalization $V_S$. Finally, smearing operations for finite groups are needed for the improved staggered fermion Hamiltonian~\cite{Gustafson:2022hjf,Gustafson:2023aai}. Completing these developments will be a necessary step toward a complete gate set for quantum simulations of \LQCD{}.

\begin{acknowledgments}
    The authors want to thank Gushu Li and Robert Pisarski for fruitful and interesting conversations related to speedups and improvements on the existing work.
    We all acknowledge the support of the U.S. Department of Energy, Office of Science, Office of High Energy Physics Quantum Information Science Enabled Discovery (QuantISED) program ``Toward Lattice QCD on Quantum Computers" with L.H. and E.G. under award numbers DE-SC0025947 and DE-SC0025940, respectively. This material is based upon work that is supported by the Visiting Scholars Award Program of the Universities Research Association (L.H.). This work was produced by Fermi Forward Discovery Group, LLC under Contract No. 89243024CSC000002 with the U.S. Department of Energy, Office of Science, Office of High Energy Physics.
\end{acknowledgments}
\begin{center}
    \textbf{Contributions} 
\end{center}
    E.G. was responsible for conception of project idea, draft writing, derivation of gauge diagonalization circuit decompositions for SU(2), and resource estimations, and was principal lead of work.
    
    \noindent L.H. was responsible for draft writing, spin diagonalization circuit derivations, gauge diagonalization calculations for SU(2) and SU(3), and gauge diagonalization circuit decompositions for SU(3) groups. 

    \noindent H.L. was responsible for supervising L.H. during the course of the project, contributed to writing and discussions on project and reviewed results to confirm accuracy.  

    \noindent E.M. was responsible for improving the squish circuits. 
\bibliography{wise}

\appendix

\section{Mapping Circuits}
\label{sec:su2map}\label{sec:su3-map}\label{sec:relabel}
Table~\ref{tab:su2angles} lists the angles $\theta_g$ and $\beta_g$ and the eigenvalue $\lambda_1$ of every element of $\mathbb{Q}_8$, $\mathbb{BT}$, and $\mathbb{BO}$. For the codes of Tab.~\ref{tab:pregister_su2}, the bits of the $p$ and $q$ registers are the following binary polynomials of the bits $x_i$ of $\ket{g}$. For $\mathbb{Q}_8$, we have
\begin{equation}
    p_1^{\mathbb{Q}_8} = x_2,\; p_2^{\mathbb{Q}_8} = x_1\bar{x}_2x_3,\; q_1^{\mathbb{Q}_8} = x_2\bar{x}_3,\; q_2^{\mathbb{Q}_8} = x_1 x_2.
    \label{eq:su2polyQ8}
\end{equation}
Then we can extend recursively to $\mathbb{BT}$ with
\begin{align}
    p_1^{\mathbb{BT}} = & \bar{x}_5\bar{x}_4 x_2 \oplus x_5(1\oplus x_1 \oplus x_2 \oplus x_3) \oplus x_4(x_1\oplus \bar{x}_3x_2)\notag\\
    p_2^{\mathbb{BT}} = & \bar{x}_5\bar{x}_4x_3\bar{x}_2x_1\notag\\
    p_3^{\mathbb{BT}} = & x_5 \oplus x_4
\end{align}
and
\begin{align}
    q_1^{\mathbb{BT}} =& \bar{x}_5\bar{x}_4\bar{x}_3x_2\oplus x_4(\bar{x}_1\oplus x_3x_2)\oplus x_5(x_2\oplus x_1)\notag\\
    q_2^{\mathbb{BT}} =& \bar{x}_5\bar{x}_4x_2x_1\oplus x_4(\bar{x}_1\oplus x_3\bar{x}_2)\oplus x_5(x_3\oplus x_1) \notag\\
    q_3^{\mathbb{BT}} =& x_5\oplus x_4.
\end{align}
Similarly, for $\mathbb{BO}$ we have
\begin{align}
    p_1^{\mathbb{BO}} = & \bar{x}_6p_1^{\mathbb{BT}}\oplus x_6\big(\bar{x}_5\bar{x}_4(1\oplus x_3\bar{x}_2\bar{x}_1\oplus \bar{x}_3x_2x_1)\notag\\
    &\oplus x_5(1\oplus x_3(\bar{x}_2\oplus \bar{x}_1))\oplus x_4\bar{x}_2\big)\notag\\
    p_2^{\mathbb{BO}} = & \bar{x}_6p_2^{\mathbb{BT}}\oplus x_6\big(\bar{x}_5\bar{x}_4(\bar{x}_3\oplus \bar{x}_2)\oplus x_5x_3\notag\\
    &\oplus x_4x_2(\bar{x}_3\oplus \bar{x}_1)\big)\notag\\
    p_3^{\mathbb{BO}} = & \bar{x}_6p_3^{\mathbb{BT}}\oplus x_6\bar{x}_4(x_3\oplus x_2\bar{x}_5)
\end{align}
and
\begin{align}
    q_1^{\mathbb{BO}} =& \bar{x}_6q_1^{\mathbb{BT}}\oplus x_6\big(1\oplus x_3\oplus \bar{x}_2(\bar{x}_5\oplus x_3x_4)\oplus \bar{x}_1x_4\big)\notag\\
    q_2^{\mathbb{BO}} =& \bar{x}_6q_2^{\mathbb{BT}}\oplus x_6\big(\bar{x}_5\bar{x}_4x_1\oplus x_5(\bar{x}_1\oplus \bar{x}_3\bar{x}_2)\notag\\
    &\oplus x_4(\bar{x}_3\oplus \bar{x}_2\oplus \bar{x}_1)\big)\notag\\
    q_3^{\mathbb{BO}} =& \bar{x}_6q_3^{\mathbb{BT}}\oplus x_6x_4\bar{x}_2.
    \label{eq:su2polyBO}
\end{align}
The flag $p(\theta;\mathbb{G})$ of Tab.~\ref{tab:pregister_su2} is 1 when the $p$ register holds the code of $\theta$, so it is the product of the bits $p_i$ (or $\bar{p}_i$) of Eqs.~\eqref{eq:su2polyQ8}--\eqref{eq:su2polyBO}, and likewise for $q(\beta;\mathbb{G})$ and Tab.~\ref{tab:qregister_su2}. For example, $p(a^+;\mathbb{BT})=p_3\bar{p}_2\bar{p}_1$. These polynomials define the truth tables from which the workflow of App.~\ref{sec:logic-simplification} builds the squish circuits costed in Eq.~\eqref{eq:su2_color_sqcosts} (Fig.~\ref{fig:q8squish} for $\mathbb{Q}_8$).

\begin{table}[!hb]
    \caption{$\theta_g$, $\beta_g$, and $\lambda_1$ of the SU(2) subgroups, with $g$ written as in Eq.~\eqref{eq:gsu2}. Here $\lambda_2=\lambda_1^*$, $a^\pm$ is defined in Eq.~\eqref{eq:apm}, and $\omega_N=e^{2\pi i/N}$.} \label{tab:su2angles}
    \centering
    \renewcommand{\arraystretch}{1.1}
    \setlength{\tabcolsep}{3.5pt}
    \begin{tabular}{cc|ccc|ccc}
    \hline\hline
    & & \multicolumn{3}{c|}{$g$} & \multicolumn{3}{c}{$-g$}\\
    $\mathbb{G}$ & $g$ & $\theta_g$ & $\beta_g$ & $\lambda_1$ & $\theta_{-g}$ & $\beta_{-g}$ & $\lambda_1$\\\hline
    $\mathbb{Q}_8$ & $1$ & $0$ & $0$ & $1$ & $0$ & $0$ & $-1$\\
     & $\mathbf{k}$ & $0$ & $0$ & $i$ & $\pi/2$ & $0$ & $i$\\
     & $\mathbf{j}$ & $\pi/4$ & $\pi/4$ & $i$ & $\pi/4$ & $-\pi/4$ & $i$\\
     & $\mathbf{jk}$ & $\pi/4$ & $0$ & $i$ & $\pi/4$ & $\pi/2$ & $i$\\\hline
    $\mathbb{BT}$ & $\mathbf{u}$ & $a^+$ & $-3\pi/8$ & $\omega_3$ & $a^-$ & $\pi/8$ & $\omega_6$\\
     & $\mathbf{u}^2$ & $a^-$ & $\pi/8$ & $\omega_3$ & $a^+$ & $-3\pi/8$ & $\omega_6$\\
     & $\mathbf{ku}$ & $a^+$ & $-\pi/8$ & $\omega_6$ & $a^-$ & $3\pi/8$ & $\omega_3$\\
     & $\mathbf{ku}^2$ & $a^+$ & $3\pi/8$ & $\omega_3$ & $a^-$ & $-\pi/8$ & $\omega_6$\\
     & $\mathbf{ju}$ & $a^-$ & $-3\pi/8$ & $\omega_6$ & $a^+$ & $\pi/8$ & $\omega_3$\\
     & $\mathbf{ju}^2$ & $a^+$ & $-\pi/8$ & $\omega_3$ & $a^-$ & $3\pi/8$ & $\omega_6$\\
     & $\mathbf{jku}$ & $a^+$ & $3\pi/8$ & $\omega_6$ & $a^-$ & $-\pi/8$ & $\omega_3$\\
     & $\mathbf{jku}^2$ & $a^-$ & $-3\pi/8$ & $\omega_3$ & $a^+$ & $\pi/8$ & $\omega_6$\\\hline
    $\mathbb{BO}$ & $\mathbf{t}$ & $\pi/4$ & $0$ & $\omega_8$ & $\pi/4$ & $\pi/2$ & $\omega_8^3$\\
     & $\mathbf{ut}$ & $\pi/4$ & $-3\pi/8$ & $i$ & $\pi/4$ & $\pi/8$ & $i$\\
     & $\mathbf{u}^2\mathbf{t}$ & $\pi/4$ & $\pi/4$ & $\omega_8^3$ & $\pi/4$ & $-\pi/4$ & $\omega_8$\\
     & $\mathbf{kt}$ & $\pi/8$ & $\pi/4$ & $i$ & $3\pi/8$ & $-\pi/4$ & $i$\\
     & $\mathbf{kut}$ & $\pi/4$ & $-\pi/8$ & $i$ & $\pi/4$ & $3\pi/8$ & $i$\\
     & $\mathbf{ku}^2\mathbf{t}$ & $3\pi/8$ & $\pi/2$ & $i$ & $\pi/8$ & $0$ & $i$\\
     & $\mathbf{jt}$ & $3\pi/8$ & $\pi/4$ & $i$ & $\pi/8$ & $-\pi/4$ & $i$\\
     & $\mathbf{jut}$ & $0$ & $0$ & $\omega_8$ & $\pi/2$ & $-\pi/4$ & $\omega_8^3$\\
     & $\mathbf{ju}^2\mathbf{t}$ & $\pi/4$ & $-\pi/4$ & $\omega_8^3$ & $\pi/4$ & $\pi/4$ & $\omega_8$\\
     & $\mathbf{jkt}$ & $\pi/4$ & $0$ & $\omega_8^3$ & $\pi/4$ & $\pi/2$ & $\omega_8$\\
     & $\mathbf{jkut}$ & $\pi/2$ & $\pi/4$ & $\omega_8$ & $0$ & $0$ & $\omega_8^3$\\
     & $\mathbf{jku}^2\mathbf{t}$ & $\pi/8$ & $\pi/2$ & $i$ & $3\pi/8$ & $0$ & $i$\\
    \hline\hline
    \end{tabular}
\end{table}

Table~\ref{tab:theta_mappings} gives the codes of the angle registers for the subgroups of SU(3).
\begin{table*}
\caption{Codes of the SU(3) angle registers. Each entry $c\mapsto v$ gives the code $c$, written as the decimal value of the register bits, and the angle it stores. The $\phi$ angles are given as the integer $k$ in $\phi=k\pi/36$. Each group uses the entries of its row and of the rows above it for the same angle, and the low-order qubits of each register that these codes need. Here $a^\pm$ is defined in Eq.~\eqref{eq:apm}, $\alpha_{1,2} = \sqrt{3\pm\sqrt{3}}$, $\alpha_{3,4} = \sqrt{6\pm2\sqrt{3}}$, and $\eta_i,\tau_i,\kappa_i$ are defined in Eq.~\eqref{eq:angle_defs}.}
\label{tab:theta_mappings}\label{tab:phi_all}
\centering
\footnotesize
\renewcommand{\arraystretch}{1.15}
\begin{tabular}{clp{0.76\textwidth}}
\hline\hline
Angle & Group & Codes $c\mapsto v$ \\\hline
$\theta_1$ & $\Delta(27)$ & $0\mapsto0$, $1\mapsto\mathrm{arctan}(\sqrt{2})$, $2\mapsto\pi/2$\\
 & $\Delta(54)$ & $3\mapsto\pi/4$\\
 & $\Sigma(36\times3)$ & $4\mapsto{a^+}$, $5\mapsto{a^-}$, $6\mapsto\mathrm{arcsec}(\alpha_3)$, $7\mapsto\mathrm{arcsec}(\alpha_4)$\\
 & $\Sigma(216\times3)$ & $8\mapsto\eta_1$, $9\mapsto\eta_2$, $10\mapsto\eta_3$, $11\mapsto\mathrm{arccot}(\sqrt{2})$, $12\mapsto\mathrm{arcsec}(\sqrt{6})$\\\hline
$\theta_2$ & $\Delta(27)$ & $0\mapsto0$, $1\mapsto\pi/2$, $2\mapsto\pi/4$\\
 & $\Sigma(36\times3)$ & $4\mapsto{a^+}$, $5\mapsto{a^-}$, $6\mapsto\mathrm{arctan}(\alpha_1)$, $7\mapsto\mathrm{arctan}(\alpha_2)$\\
 & $\Sigma(216\times3)$ & $8\mapsto\mathrm{arctan}(\sqrt{3/2})$, $9\mapsto\mathrm{arctan}(\sqrt{2/3})$, $10\mapsto\mathrm{arctan}(\sqrt{2})$, $11\mapsto\mathrm{arccot}(\sqrt{2})$, $12\mapsto\tau_1$, $13\mapsto\tau_2$, $14\mapsto\tau_3$, $15\mapsto\pi/3$, $28\mapsto\kappa_1$, $29\mapsto\kappa_2$, $30\mapsto\kappa_3$, $31\mapsto\pi/6$\\\hline
$\theta_3$ & $\Delta(27)$ & $0\mapsto0$, $1\mapsto\pi/2$, $2\mapsto\pi/4$\\
 & $\Sigma(36\times3)$ & $3\mapsto\mathrm{arctan}(\sqrt{3}+1)$, $4\mapsto\mathrm{arctan}(\sqrt{3}-1)$, $6\mapsto\mathrm{arccot}(\sqrt{3}+1)$, $7\mapsto\mathrm{arccot}(\sqrt{3}-1)$\\
 & $\Sigma(216\times3)$ & $8\mapsto\tau_1$, $9\mapsto\tau_2$, $10\mapsto\tau_3$, $11\mapsto\mathrm{arctan}(2)$, $12\mapsto\kappa_1$, $13\mapsto\kappa_2$, $14\mapsto\kappa_3$, $15\mapsto\mathrm{arccot}(2)$\\\hline
$\phi_2$ & $\Delta(27)$ & $0\mapsto0$, $1\mapsto-27$, $2\mapsto-21$, $3\mapsto21$, $4\mapsto-18$, $5\mapsto-33$, $6\mapsto33$, $7\mapsto18$, $8\mapsto12$, $9\mapsto27$\\
 & $\Delta(54)$ & $10\mapsto-15$, $11\mapsto24$, $12\mapsto-12$, $13\mapsto-32$, $14\mapsto9$, $15\mapsto14$, $16\mapsto15$, $17\mapsto-28$, $18\mapsto28$, $19\mapsto36$, $20\mapsto-14$, $21\mapsto32$\\
 & $\Sigma(72\times3)$ & $22\mapsto-30$, $23\mapsto-24$, $24\mapsto30$\\
 & $\Sigma(216\times3)$ & $25\mapsto-16$, $26\mapsto16$, $27\mapsto-48$, $28\mapsto48$, $29\mapsto-36$\\\hline
$\phi_4$ & $\Delta(27)$ & $0\mapsto0$, $1\mapsto-18$, $2\mapsto6$, $3\mapsto18$, $4\mapsto-6$, $5\mapsto-30$, $6\mapsto12$, $7\mapsto30$\\
 & $\Delta(54)$ & $8\mapsto22$, $9\mapsto-12$, $10\mapsto4$, $11\mapsto2$, $12\mapsto-2$, $13\mapsto14$, $14\mapsto36$, $15\mapsto-14$, $16\mapsto-4$, $17\mapsto-22$\\
 & $\Sigma(36\times3)$ & $18\mapsto8$, $32\mapsto-16$, $33\mapsto24$, $34\mapsto-8$, $35\mapsto16$\\
 & $\Sigma(72\times3)$ & $36\mapsto-20$, $37\mapsto20$, $38\mapsto-24$, $39\mapsto-32$, $40\mapsto28$, $41\mapsto-28$, $42\mapsto32$\\
 & $\Sigma(216\times3)$ & $43\mapsto48$, $44\mapsto-42$, $45\mapsto-48$, $46\mapsto42$\\\hline
$\phi_5$ & $\Delta(27)$ & $0\mapsto0$, $1\mapsto-12$, $2\mapsto-18$, $3\mapsto6$, $4\mapsto18$, $5\mapsto-6$, $6\mapsto-30$, $7\mapsto30$\\
 & $\Delta(54)$ & $8\mapsto24$, $9\mapsto-24$, $10\mapsto2$, $11\mapsto-2$, $12\mapsto14$, $13\mapsto12$, $14\mapsto-14$\\
 & $\Sigma(216\times3)$ & $16\mapsto-16$, $17\mapsto22$, $19\mapsto10$, $20\mapsto4$, $21\mapsto-26$, $23\mapsto26$, $24\mapsto-10$, $25\mapsto16$, $26\mapsto-4$, $27\mapsto-22$\\
\hline\hline
\end{tabular}
\end{table*}

The optimization of App.~\ref{sec:logic-simplification} is free to reassign the codes of an angle register, since only the map from group element to angle matters. This often lowers the T count. For example, the $\phi_5$ squish circuit of $\Delta(54)$ requires 340 T gates with the codes of Tab.~\ref{tab:phi_all} and 252 with the codes of Tab.~\ref{tab:relabel}. A relabeling does not change the number of qubits in a register, and therefore the flag costs of Tab.~\ref{tab:su3flagcomp} are unchanged. Additionally, for elements whose diagonalization does not depend on a given angle, the code of that angle is left free in the optimization. The relabelings used by the circuits in Eq.~\eqref{eq:su2_color_sqcosts} and Tabs.~\ref{tab:su3squishcosts} and \ref{tab:su2hopsquishcosts} are listed in Tab.~\ref{tab:relabel}.

\begin{table}
\caption{Register relabelings used by the optimized squish circuits. An entry $c\to c'$ means that the circuit uses code $c'$ for the value with code $c$ in Tabs.~\ref{tab:pregister_su2} and \ref{tab:theta_mappings} or in the eigenvalue tables of Sec.~\ref{sec:hopping}, with codes as decimal integers. Codes and registers not listed are unchanged.}
\label{tab:relabel}
\centering
\footnotesize
\begin{tabular}{llp{0.62\columnwidth}}
\hline\hline
Group & Reg. & Relabeling \\\hline
$\mathbb{BO}$ & $p$ & $5\to6$, $6\to3$\\
$\mathbb{BO}$ & $q$ & $6\to7$, $7\to6$\\
$\mathbb{BO}$ & eig. & $5\to6$, $6\to5$\\
$\mathbb{BT}$ & $p$ & $5\to7$\\
$\mathbb{BT}$ & $q$ & $6\to7$, $7\to6$\\
$\Delta(27)$ & $\phi_2$ & $1\to12$, $2\to10$, $3\to2$, $5\to13$, $6\to8$, $9\to3$\\
$\Delta(27)$ & $\phi_4$ & $1\to0$, $2\to1$, $3\to2$, $5\to7$, $7\to6$\\
$\Delta(27)$ & $\phi_5$ & $2\to0$, $3\to1$, $4\to2$, $5\to3$, $6\to4$, $7\to6$\\
$\Delta(54)$ & $\phi_4$ & $0\to26$, $1\to18$, $2\to0$, $3\to1$, $4\to22$, $5\to11$, $6\to30$, $7\to4$, $9\to25$, $11\to24$, $12\to27$, $13\to8$, $15\to20$\\
$\Delta(54)$ & $\phi_5$ & $1\to13$, $2\to7$, $3\to5$, $4\to6$, $5\to9$, $6\to4$, $7\to3$, $8\to11$, $9\to1$, $10\to12$, $11\to14$, $12\to15$, $13\to8$, $14\to10$\\
$\Delta(54)$ & eig. & $0\to4$, $2\to3$, $3\to0$, $4\to7$, $5\to2$, $6\to5$\\
$\Sigma(36\times3)$ & $\theta_1$ & $3\to4$, $4\to5$, $5\to3$\\
$\Sigma(36\times3)$ & $\theta_2$ & $4\to3$, $5\to4$, $6\to7$, $7\to6$\\
$\Sigma(36\times3)$ & $\theta_3$ & $3\to4$, $4\to6$, $6\to3$\\
$\Sigma(36\times3)$ & $\phi_2$ & $1\to29$, $2\to28$, $3\to8$, $5\to3$, $6\to25$, $7\to1$, $11\to0$, $13\to19$, $17\to21$, $18\to24$, $19\to2$, $21\to13$\\
$\Sigma(36\times3)$ & $\phi_4$ & $0\to44$, $1\to6$, $2\to13$, $3\to36$, $4\to43$, $5\to57$, $6\to27$, $7\to37$, $9\to12$, $11\to31$, $12\to62$, $13\to42$, $14\to24$, $15\to18$, $18\to32$, $32\to54$, $33\to1$, $34\to20$, $35\to39$\\
$\Sigma(36\times3)$ & $\phi_5$ & $0\to4$, $1\to9$, $2\to13$, $3\to12$, $4\to1$, $5\to15$, $6\to11$, $9\to3$, $10\to5$, $11\to6$, $12\to14$, $13\to0$, $14\to10$\\
$\Sigma(72\times3)$ & $\theta_1$ & $3\to4$, $4\to7$, $7\to3$\\
$\Sigma(72\times3)$ & $\theta_2$ & $5\to6$, $6\to3$, $7\to5$\\
$\Sigma(72\times3)$ & $\theta_3$ & $3\to4$, $4\to6$, $6\to3$, $7\to5$\\
\hline\hline
\end{tabular}
\end{table}

\section{Boolean Functions Simplifications}
\label{sec:logic-simplification}

\begin{figure*}[p]
    \centering
    \includegraphics[width=0.72\linewidth]{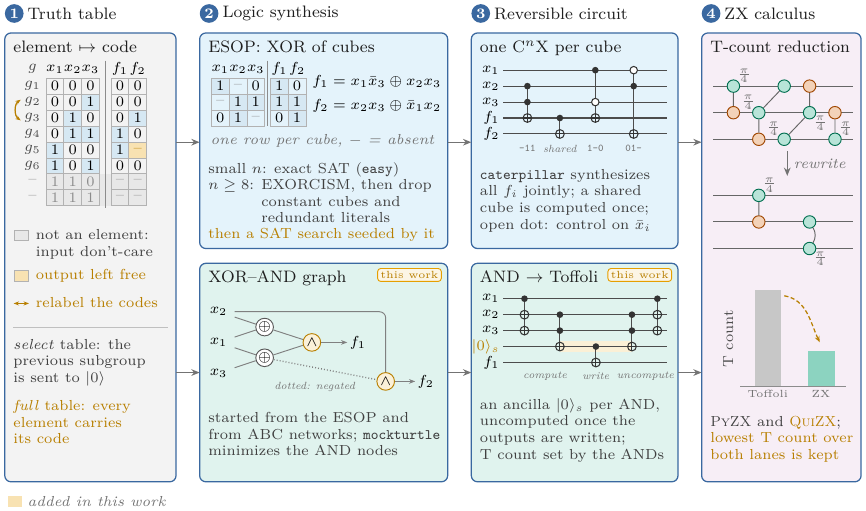}
    \caption{Workflow for the squish circuit synthesis, shown on a toy table with $n=3$ inputs and $m=2$ outputs. (1) The truth table maps each group element to a code. Codes of no element (gray) and outputs that do not affect the diagonalization are don't-cares. (2) Each set of functions is minimized as an ESOP and as an XOR-AND graph. (3) The ESOP gives one C$^n$X gate per cube, and each AND node a Toffoli gate into an ancilla $\ket{0}_s$. (4) Each circuit is simplified with \textsc{PyZX} and \textsc{QuiZX}. Box colors mark the codes used: blue for the ESOP tools (\texttt{easy}, EXORCISM, \texttt{caterpillar}), green for the XAG tools (ABC, \texttt{mockturtle}), purple for the ZX tools, and gray for our own scripts.}
    \label{fig:squish-workflow}
\end{figure*}

Here, we describe our workflow for simplifying the Boolean functions 
that define the squish operators, 
summarized in Fig.~\ref{fig:squish-workflow}. 
Each squish operator may be viewed as a quantum oracle defined by $m$ Boolean 
functions. Specifically, given Boolean functions $(f_1, \ldots, f_m)$ with
\begin{align}
    f_i : \{0,1\}^n \to \{0,1\},
\end{align}
the corresponding squish operator acts as
\begin{align}
    \mathcal{S}_f & \ket{x_1, \ldots, x_n}\ket{y_1, \ldots, y_m}\notag\\
    &= \ket{x_1, \ldots, x_n} 
    \ket{y_1 \oplus f_1(\mathbf{x}), \ldots, y_m \oplus f_m(\mathbf{x})},
\end{align}
where $\mathbf{x} := (x_1, \ldots, x_n) \in \{0,1\}^n$. Throughout what follows, 
we initialize the ancilla register at $y_1 = \cdots = y_m = 0$.

In our setting, the input strings to the functions $f_i$ label the group elements. 
In most cases, however, some binary strings of length $n$ do not correspond to a 
group element. For example, for $\mathbb{BT}$, we 
have $n = 5$ while $|\mathbb{BT}| = 24$, so that $2^5 - 24 = 8$ binary strings 
do not correspond to any $g$. These strings are referred to as 
\emph{don't-care} inputs. Consequently, the functions $f_i$ are Boolean functions 
with potentially don't-care inputs. The presence of don't-care inputs is an 
opportunity for optimization. Several Boolean minimization algorithms exploit this freedom.

The squish operator can be built directly from 
C$^n$X gates when each function $f_i$ is expressed in 
Exclusive-OR Sum-of-Products (ESOP) form~\cite{sasao1993exact,schmitt2019scaling}. 
An ESOP expression is a two-level representation in which a function is written 
as an XOR of products of literals. Each such product is called a \emph{cube}. 
Within a cube, each variable carries one of three possible \emph{polarities}. 
In the \emph{absent} polarity ($-$), the variable does not appear in the product. 
In the \emph{positive} polarity ($x_i$), the variable appears uncomplemented, and 
in the \emph{negative} polarity ($\bar{x}_i$), it appears complemented.%
\footnote{Equivalently, the absent polarity means that the product is independent 
of that variable, the positive polarity leaves the input bit unchanged, and the 
negative polarity flips it.}

Each cube in an ESOP expression then corresponds to a single 
C$^n$X, with the control qubits being the variables of non-absent 
polarity and the target being the $i$-th ancilla qubit. The circuit complexity 
is therefore measured by the total number of cubes and the weight of each cube in the ESOP form. In this work, we focus on minimizing 
the number of cubes, a problem for which no efficient exact algorithm is known~\cite{Riener:2018esop}. For functions 
with a small number of variables, exact solutions can be obtained via SAT-based 
methods. In particular, we use the \texttt{easy} 
library~\cite{Riener:2018esop,Soeken:2018epfl}.

For $n \geq 8$ input qubits, SAT-based exact minimization becomes infeasible, and 
we instead apply the EXORCISM heuristic~\cite{mishchenko2001fast}.
Although EXORCISM supports don't-care inputs in principle, the current 
implementation fixes all don't-care entries before it returns, so it may miss some 
simplifications. We recover some of this freedom via two post-processing steps 
that implicitly reassign don't-care values while preserving the 
function on the care set.

The first of these steps eliminates constant cubes. A cube that evaluates to $0$ 
on every care input is dropped outright. A cube that evaluates to $1$ on every 
care input is replaced by the constant term $\mathbf{1}$. If $\mathbf{1}$ is 
already present, the two annihilate under XOR and both are removed. The second 
step reduces the weight of the remaining cubes. For each cube, we iterate over 
its literals and tentatively mark each one absent. If the modified cube agrees 
with the original on every care input, the literal is 
removed. Each literal is tested independently, yielding a 
cube of reduced weight.

Once the ESOP forms of $(f_1, \ldots, f_m)$ have been minimized, the circuit is synthesized using the \texttt{caterpillar} library~\cite{Soeken:2018epfl}. 
In this step, all functions $f_1, \ldots, f_m$ are synthesized jointly, so that 
C$^n$X whose control structure is shared across multiple functions 
are reused. The resulting circuit is then further simplified using 
the ZX calculus~\cite{Duncan2020graphtheoretic,Kissinger:2020tcount,kissinger2020Pyzx}, 
which can eliminate additional redundancies invisible at 
the ESOP level.

For the circuits used, we extended this workflow in four ways. First, the ESOP returned by EXORCISM is used as the starting point of a SAT-based search for an ESOP with fewer cubes. Second, in addition to the direct synthesis from the ESOP, we construct each set of functions as an XOR-AND graph (XAG) and minimize its number of AND nodes with the \texttt{mockturtle} library~\cite{Soeken:2018epfl}. The minimization is started both from the ESOP of the first step and from networks of the truth table built by ABC~\cite{Brayton:2010abc}. Each AND node is computed into an ancilla $\ket{0}_s$ with a Toffoli gate and uncomputed. The T count is then controlled by the multiplicative complexity of the functions~\cite{Meuli:2019mc}.

The remaining two extensions act on the encoding and on the final circuit. Third, since only the map from group element to angle matters, we search over relabelings of the register codes (App.~\ref{sec:relabel}). We also leave free the outputs of elements whose diagonalization does not depend on a given angle. Fourth, the resulting circuits are simplified with both \textsc{PyZX}~\cite{kissinger2020Pyzx} and \textsc{QuiZX}~\cite{quizx}. For each table we keep the circuit with the lowest T count, whether it came from the ESOP or from the XAG. Language-model-guided circuit searches have recently been applied to similar primitives as well~\cite{Gu:2026nkq}.

For $\Delta(27)$ and $\Delta(54)$, where the original workflow used the same truth tables as ours, the extended workflow lowers the total T count of $U_{\rm sq.}$ from 553 to 199 and from 1297 to 455, a factor of 2.8.

\end{document}